%% file: main.tex
\documentclass[letterpaper,twocolumn,10pt]{article}
\usepackage{usenix}

\usepackage{tikz}
\usepackage{amsmath}
\usepackage[T1]{fontenc}
\input{packages}

\usepackage{filecontents}

\begin{document}

\date{}

\title{\Large \bf NEAT: A Decentralized High-Performance Cross-Chain Bridge}


\author{
    {\rm Liangrong Chen$^{1}$ \quad
    Ru Cheng$^{1}$ \quad
    Maofan Yin$^{2,3}$ \quad
    Lizan Zhou$^{2}$ \quad
    Chenyuan Wu$^{1}$}\\[0.5em]
    $^{1}$City University of Hong Kong \quad
    $^{2}$Lyquor Labs \quad
    $^{3}$UC Santa Barbara
}

\maketitle

\input{sec_abstract}
\input{sec_intro}
\input{sec_background}
\input{sec_overview}
\input{sec_design}
\input{sec_proof}
\input{sec_application}
\input{sec_evaluation}
\input{sec_related}
\input{sec_conclusion}

\balance
\bibliographystyle{plain}
\bibliography{_bridges, _blockchain, _related_work}

\end{document}

%% file: packages.tex
\usepackage[symbol]{footmisc}
\usepackage{filecontents}
\usepackage{graphicx}
\usepackage{hhline}
\usepackage{xspace}
\usepackage{balance}
\usepackage{url}
\usepackage{colortbl}
\usepackage[dvipsnames]{xcolor}
\usepackage{multirow}
\usepackage{algorithmicx}
\usepackage{algpseudocode}
\usepackage{multicol}
\usepackage{capt-of}
\usepackage{tikz}
\usepackage{amsmath}
\usepackage{enumerate}
\usepackage{enumitem}
\usepackage{orcidlink}
\usepackage{amssymb}
\usepackage{float}
\usepackage{xurl}
\usepackage{hyperref}
\hypersetup{
  colorlinks=true,
  urlcolor=blue
}
\usepackage{graphicx}
\usepackage{subcaption}
\usepackage{svg}
\usepackage[letterpaper,textwidth=7in,textheight=9in,columnsep=0.32in]{geometry}

\usepackage{booktabs}
\usepackage{mathptmx}
\usepackage{adjustbox}
\usepackage{algorithmicx}
\usepackage{algorithm}
\usepackage{algpseudocode}
\usepackage{varwidth}
\usepackage{amsfonts}
\usepackage{textcomp}
\usepackage{gensymb}
\usepackage{makecell}
\usepackage{tabularx}
\usepackage{array}
\usepackage{dsfont}
\usepackage{epsfig}
\usepackage{mathtools}
\usepackage{cleveref}
\usepackage{bm}
\usepackage{subcaption}
\usepackage{svg}
\usepackage{amsthm}
\usepackage{tikz}
\usepackage{pifont}
\usepackage{bm}

\usepackage{todonotes}

\usepackage{amsthm}

\newtheoremstyle{compact}
    {2pt}       
    {2pt}       
    {\itshape}
    {}
    {\bfseries}
    {.}
    {0.5em}
    {}

\theoremstyle{compact}
\newtheorem{theorem}{Theorem}

\usepackage{etoolbox}
\makeatletter
\patchcmd{\proof}
    {\topsep6\p@\@plus6\p@\relax}
    {\topsep2pt\relax}
    {}{}
\makeatother
\AfterEndEnvironment{proof}{\vspace{-8pt}}
\AfterEndEnvironment{theorem}{\vspace{-6pt}}
\AfterEndEnvironment{lemma}{\vspace{-3pt}}

\newtheorem{definition}{Definition}
\usepackage[most]{tcolorbox}

\newtcolorbox{note}{
    enhanced,
    colback=gray!8,       
    colframe=gray!8,      
    boxrule=0pt,
    borderline west={1.2pt}{0pt}{black}, 
    arc=1mm,              
    left=6pt,
    right=6pt,
    top=5pt,
    bottom=5pt,
    before skip=6pt,
    after skip=6pt,
}

\newcommand{\InlineComment}[1]{{\color{gray}// #1}}

\algrenewcommand\algorithmicindent{1.0em}

\newcommand{\circnum}[1]{%
\tikz[baseline=(char.base)]{
\node[shape=circle,fill=black,inner sep=0.8pt] (char)
{\color{white}\small\bfseries #1};}}

\newcommand{\event}[3]{
    \ifthenelse
    {\equal{#3}{}}
    {\ap{#1.\textrm{#2}}}
    {\ap{#1.\textrm{#2} \mid #3}}
}

\algnewcommand\Instance[2]{\State #1, \textbf{instance} #2}
\algnewcommand\InstanceSystem[3]{\State #1, \textbf{instance} #2, \textbf{system} #3}
\algnewcommand\Trigger[3]{\State \textbf{trigger} $\event{#1}{#2}{#3}$}
\algnewcommand\Schedule[1]{\State \textbf{schedule} $#1$}
\algnewcommand\Cancel[1]{\State \textbf{cancel} $#1$}
\algnewcommand\Broadcast[1]{\State \textbf{broadcast} $#1$}
\algnewcommand\Import[1]{\State \textbf{import} $#1$}

\algnewcommand\Not{\textbf{ not }}
\algnewcommand\AndT{\textbf{ and }}
\algnewcommand\OrT{\textbf{ or }}
\algnewcommand\In{\textbf{ in }}

\algsetblockdefx[Implements]{Implements}{EndImplements}{}{}{\textbf{Implements:}}{}
\algsetblockdefx[Uses]{Uses}{EndUses}{}{}{\textbf{Uses:}}{}
\algblockdefx[Init]{Init}{EndInit}[1] {\textbf{Init}(#1):}  {} \algtext*{EndInit}
\algsetblockdefx[Parameters]{Parameters}{EndParameters}{}{}{\textbf{Parameters:}}{}
\algsetblockdefx[Struct]{Struct}{EndStruct}{}{}[1]{\textbf{Struct} $#1$ \textbf{contains}}{}

\algsetblockdefx[Upon]{Upon}{EndUpon}{}{}[1]{\textbf{upon} $#1$ \textbf{do}}{}
\algsetblockdefx[UponExists]{UponExists}{EndUponExists}{}{}[2]{\textbf{upon exists} $#1$ \textbf{such that} $#2$ \textbf{do}}{}
\algsetblockdefx[UponCondition]{UponCondition}{EndUponCondition}{}{}[1]{\textbf{upon} $#1$ \textbf{do}}{}
\algsetblockdefx[UponEvent]{UponEvent}{EndUponEvent}{}{}[1]{\textbf{upon event} $#1$ \textbf{do}}{}
\algsetblockdefx[UponMsg]{UponMsg}{EndUponMsg}{}{}[2]{\textbf{upon receiving} $#1$ \textbf{from} $#2$ \textbf{do}}{}
\algsetblockdefx[UponReceivingX]{UponReceivingX}{EndUponReceivingX}{}{}[3]{\textbf{upon receiving #1} $#2$ \textbf{from} $#3$ \textbf{do}}{}
\algsetblockdefx[UponObserving]{UponObserving}{EndUponObserving}{}{}[2]{\textbf{upon observing} #1 \textbf{on} $#2$ \textbf{do}}{}
\algsetblockdefx[UponReceivingFrom]{UponReceivingFrom}{EndUponReceivingFrom}{}{}[2]{\textbf{upon receiving} $#1$ \textbf{from node} $#2$ \textbf{do}}{}
\algsetblockdefx[UponReceiving]{UponReceiving}{EndUponReceiving}{}{}[1]{\textbf{upon receiving} $#1$ \textbf{do}}{}

\algsetblockdefx[UponSequencedOn]{UponSequencedOn}{EndUponSequencedOn}{}{}[2]{\textbf{upon} $#1$ \textbf{being sequenced on chain} $#2$ \textbf{do}}{}

\algsetblockdefx[UponExecuting]{UponExecuting}{EndUponExecuting}{}{}[2]{\textbf{upon node} $#1$ \textbf{executing} $#2$ \textbf{do}}{}

\algsetblockdefx[Process]{Process}{EndProcess}{}{}[2]{\textbf{process} \emph{#1}($#2$) \textbf{:}}{}
\algsetblockdefx[Function]{Function}{EndFunction}{}{}[2]{\textbf{function} \emph{#1}($#2$) \textbf{:}}{}
\algsetblockdefx[Procedure]{Procedure}{EndProcedure}{}{}[2]{\textbf{procedure} \emph{#1}($#2$) \textbf{is}}{}
\algsetblockdefx[FunctionNoArgs]{FunctionNoArgs}{EndFunctionNoArgs}{}{}[1]{\textbf{function} \emph{#1}() \textbf{:}}{}
\algsetblockdefx[Interface]{Interface}{EndInterface}{}{}[2]{\textbf{interface} \emph{#1}($#2$) \textbf{:}}{}

\algdef{SE}[DoUntil]{DoUntil}{EndDoUntil}{\textbf{do}}[1]{\textbf{until} $#1$}
\algsetblockdefx[Struct]{Struct}{EndStruct}{}{}[1]{\textbf{Struct} $#1$ \textbf{contains}}{}
\algsetblockdefx[IfExists]{IfExists}{EndIfExists}{}{}[2]{\textbf{if exists} $#1$ \textbf{such that} $#2$ \textbf{then}}{\textbf{end if}}
\algsetblockdefx[While]{While}{EndWhile}{}{}[1]{\textbf{while} $#1$ \textbf{do}}{\textbf{end while}}
\algsetblockdefx[NTimes]{NTimes}{EndNTimes}{}{}[1]{\textbf{for} $#1$ \textbf{times do}}{\textbf{end for}}
\algsetblockdefx[For]{For}{EndFor}{}{}[3]{\textbf{for} $#1 \in #2..#3$ \textbf{do}}{\textbf{end for}}
\algsetblockdefx[ForAll]{ForAll}{EndForAll}{}{}[2]{\textbf{for} $#1 \in #2$ \textbf{do}}{\textbf{end for}}

\algnotext{EndProcedure}
\algnotext{EndInit}
\algnotext{EndUponReceiving1}
\algnotext{EndUponReceiving}
\algnotext{EndUponReceivingFrom}
\algnotext{EndUponSequencedOn}
\algnotext{EndUponExecuting}
\algnotext{EndUponObserving}

%% file: sec_abstract.tex
\begin{abstract}
Cross-chain bridges are used extensively in the blockchain industry, yet they still suffer from high latency and their design principles are rarely scrutinized. In this paper, we first dissect the design of four production bridges and uncover several fundamental limitations. Existing bridges enforce a global, rigid certification model, limiting applications' ability to customize and update verification rules as their security and latency requirements evolve. Further, their coupled ordinary and governance message paths lead to either degraded performance or weak synchronization guarantees. To address these challenges, we present NEAT, a decentralized cross-chain bridge combining self-governed verification with efficient message processing. NEAT isolates verification into per-application instances with customizable rules and application-controlled configuration updates, while separating off-chain message certification from on-chain governance coordination. NEAT further permits out-of-order execution within each epoch and reclaims replay-protection state at epoch boundaries, enabling concurrent message processing with bounded on-chain storage. Extensive experiments across 30 source-target chain pairs among six mainnets show that NEAT outperforms CCIP v1 by 4.9$\times$--33.6$\times$ and Axelar by 3.2$\times$--24.2$\times$, while outpacing LayerZero v2 and CCIP v2 by 1.2$\times$--14.3$\times$.

\end{abstract}

%% file: sec_intro.tex
\section{Introduction}

The rapid growth of specialized blockchains has increased demand for applications that coordinate state across multiple ledgers, with examples ranging from multi-chain decentralized finance (DeFi)~\cite{cheng2026furion,ccs24rolling,sp23sokdefi}, cross-chain governance~\cite{usenix25vbe,tse25dao,fc24dao}, to cross-chain agentic workflows~\cite{chen2026agentchain,emnlp24cryptotrade,www25hedgeagents,iclr26timi}. Despite their different goals, these applications face a common verification challenge. Since blockchains maintain separate states under their respective consensus protocols, a target chain cannot authenticate source-chain events on its own. Cross-chain bridges~\cite{xie2022zkbridge,sp24sok,osdi25picsou,raid24bridges} close this gap by proving to the target chain that a source-chain event is valid and finalized before execution can proceed.

Existing bridges establish this assurance through two primary verification models~\cite{sp24sok}. Under \textit{native verification}, the target chain verifies source-chain consensus state and message inclusion directly through on-chain light clients~\cite{ibc,flyclient} or zero-knowledge proofs~\cite{xie2022zkbridge}. \textit{External verification} instead delegates validation to an external committee of validators. Committee members monitor finalized source-chain blocks to validate each message against confirmation rules, signing endorsements that are aggregated into a certificate for the target chain to verify. Despite the widespread adoption of cross-chain bridges, systematic studies examining their architectural design space and empirical performance remain rare. To bridge this gap, we systematically analyze the design principles of major production bridges~\cite{axelar,ccip_v1,ccip_v2,layerzero,wormhole} alongside a real-world trace of over 5 million cross-chain messages. Our investigation not only reveals poor performance, but also identifies two fundamental limitations of existing bridges.

First, existing bridges overlook applications' demand for customizable certification rules. Specifically, applications need control over their verification configurations and the ability to update them at runtime. Even on the same source-target chain pair, applications differ widely in how they balance security against latency, as well as in their per-verifier validation logic. For example, high-value cross-chain governance may prioritize security over speed, demanding a large committee and a strict threshold to verify DAO votes. By contrast, a latency-sensitive DeFi transfer may favor a leaner committee for rapid certification while enforcing application-specific escrow checks. Applications must also be able to adjust these configurations as their requirements evolve. Existing bridges, however, fail to meet these demands: they either impose a fixed and monolithic configuration~\cite{axelar,ccip_v1}, or restrict customization to selecting provider-governed modules~\cite{layerzero,ccip_v2}.

Second, existing bridges couple normal message certification with governance coordination, forcing applications into an unnecessary trade-off between runtime efficiency and self-governed reconfiguration. Specifically, coordination-chain-based bridges~\cite{axelar} maintain governance state on a dedicated blockchain, yet route every ordinary message through the same consensus path, incurring severe performance bottlenecks. Other attestation designs~\cite{ccip_v1,layerzero,wormhole} instead bypass per-message consensus by certifying messages off-chain, but lack an on-chain sequencing layer to order and synchronize dynamic committee updates. Under either architecture, applications cannot pair fast off-chain certification with consistent, application-driven reconfiguration.

To address these limitations, we present NEAT, a decentralized cross-chain bridge that combines self-governed verification with low-latency message delivery. NEAT isolates verification into per-application instances with configurable committees, endorsement thresholds, and verification rules, enabling independent verification governance for each application. To keep governance coordination off the critical path of routine calls, NEAT separates processing into two paths. On the \emph{normal path}, committee members read the active configuration and endorse ordinary cross-chain calls off-chain; the resulting certificates are submitted directly to the target chain. On the \emph{reconfiguration path}, off-chain committee members collectively certify proposed configuration updates using the same endorsement mechanism, while an on-chain sequencing layer orders the updates and synchronizes the new configuration across committee members and the target chain. Applications can thus evolve their verification configurations without relying on a bridge-wide administrator.

NEAT further achieves concurrent message execution with bounded on-chain state. Since cross-chain certificates can be resubmitted over untrusted networks, target chains must track a unique nonce per message to prevent replay attacks, yet existing bridges struggle to do so without sacrificing concurrency or storage efficiency. Using sequential nonces keeps state compact via a single counter but causes head-of-line blocking when earlier messages stall~\cite{ccip_v1}, whereas recording unordered nonces allows concurrent execution at the cost of unbounded historical state~\cite{axelar,ccip_v2}. NEAT resolves this tension through epoch-bounded replay protection. Within an active epoch, the target tracks consumed nonces in an unordered set with maximum capacity, allowing independent calls to execute concurrently. Upon epoch rollover or reconfiguration, it advances the epoch to reject stale certificates and clears the set to reclaim storage. This design enforces at-most-once execution on the target chain and maintains strong synchronization between the source and target chains, underpinning NEAT's liveness guarantee across reconfigurations.
We implement NEAT in Rust, with verification rules compiled to WebAssembly and target contracts for EVM-compatible chains and Solana. Our experiments use real-world cross-chain transfers across 30 directed source-target chain pairs among six mainnets (Ethereum, Arbitrum, Base, BNB Chain, Avalanche, and Solana), comparing NEAT against four deployed bridges (Axelar, LayerZero v2, CCIP v1, and CCIP v2) using production traces totaling over 5 million messages. NEAT achieves 1.4--2.9~s median latency on five target chains and 12.6~s on Ethereum, outperforming CCIP v1 by 4.9$\times$--33.6$\times$ and Axelar by 3.2$\times$--24.2$\times$, while outpacing LayerZero v2 and CCIP v2 by 1.2$\times$--14.3$\times$.

In summary, this paper makes the following contributions:
\begin{itemize}[
        leftmargin=1em,
        rightmargin=0pt,
        itemsep=2pt,
        topsep=1pt,
        parsep=0pt,
        partopsep=0pt
    ]
    \item We systematically analyze the architectures of deployed bridges to identify key design limitations, empirically measure their performance using over 5 million messages across 30 directed source-target pairs, and make the resulting dataset publicly available.
    \item We propose NEAT, a novel cross-chain certification protocol that combines customizable, self-governed verification with efficient message delivery.
    \item We formalize NEAT's certification and reconfiguration protocols and prove its safety and liveness on the normal path and across configuration changes.
    \item We implement NEAT for five EVM-compatible chains and Solana, demonstrating substantial latency reductions over four production bridges and robustness under proposer and network failures.
\end{itemize}


%% file: sec_background.tex
\vspace{-1.5em}
\section{Cross-Chain Bridge Landscape}
\vspace{-0.5em}
\label{sec:background}
In this section, we first review the verification models adopted by existing bridges (\S\ref{subsec:verification}), then trace the cross-chain message lifecycle (\S\ref{subsec:lifecycle}), and finally identify the architectural limitations that motivate NEAT 
(\S\ref{subsec:limitations}).



\vspace{-0.8em}
\subsection{Message Verification Models}
\label{subsec:verification}
Existing cross-chain bridges differ primarily in how the target chain establishes the validity of a source-chain message.

\noindent\textbf{Native verification (on-chain proofs).}
The target chain directly verifies whether a message is recorded in a confirmed source-chain block using on-chain light clients~\cite{flyclient} or zero-knowledge proofs~\cite{xie2022zkbridge}, without relying on an external trusted committee. However, it requires source-specific verification logic, making it costly to support heterogeneous blockchains.

\noindent \textbf{External verification (off-chain committee).}
External verification delegates source-chain verification to a committee of external validators. Committee members check whether a message is recorded on the source chain and satisfies the required confirmation policy.
The target chain accepts a message after verifying endorsements from a sufficient number of committee members. This simplifies support for heterogeneous source chains, but message integrity also depends on the external committee. Widely deployed bridges such as Axelar~\cite{axelar}, Wormhole~\cite{wormhole}, and CCIP~v1~\cite{ccip_v1} follow this model. 

\noindent \textbf{Composable verification.}
The verification approaches above can also be combined. For example, LayerZero~v2~\cite{layerzero} and CCIP~v2~\cite{ccip_v2} allow applications to combine multiple verifiers, each using its own mechanism, such as committee endorsements or light-client proofs. The resulting trust assumptions depend on the selected verifiers.



\subsection{Cross-Chain Message Lifecycle}
\label{subsec:lifecycle}
\begin{figure}[t]
    \centering
    \includegraphics[width=0.5\textwidth]{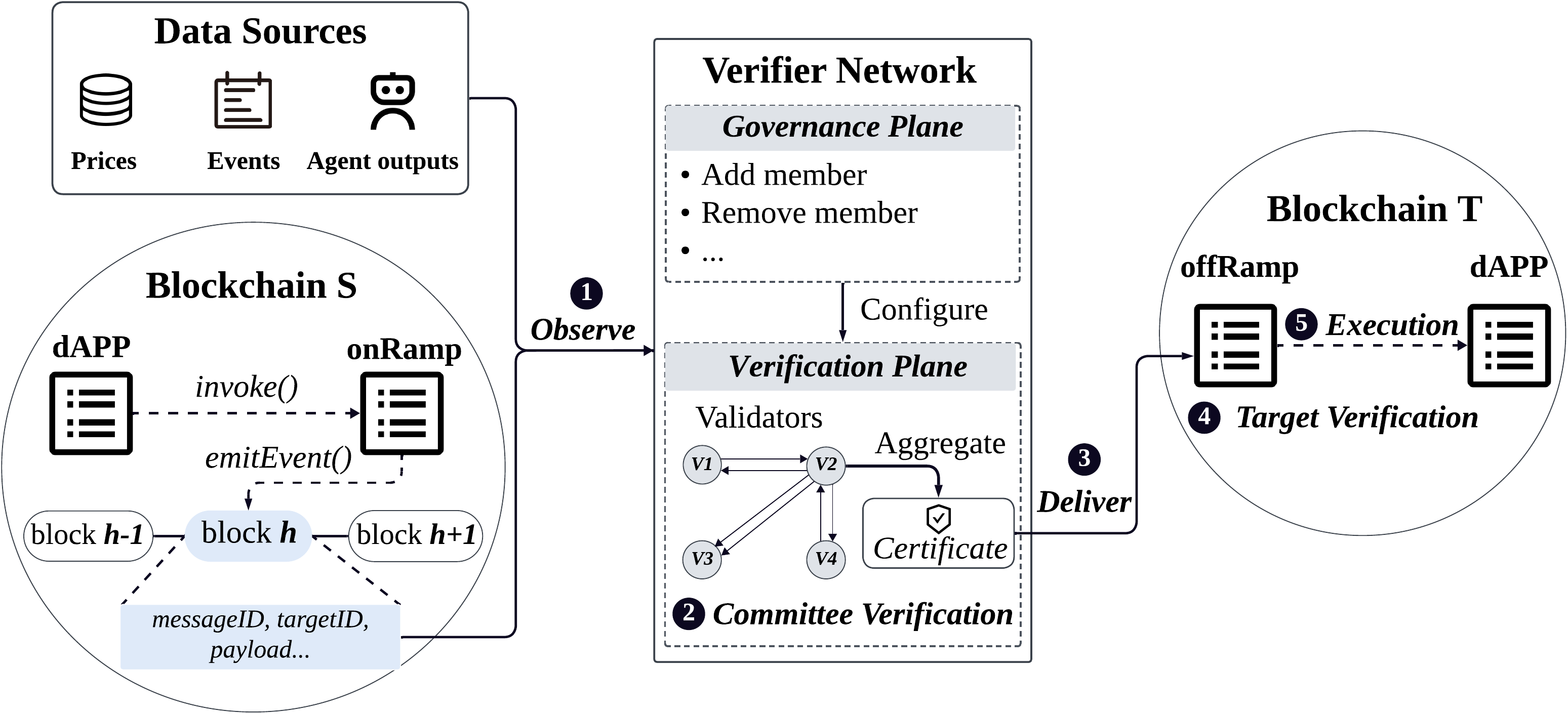}
    \caption{Architecture of committee-based verification.}
    \label{fig:existing_bridges}
\end{figure}



Given their widespread adoption in industry, we focus on the external and composable verification models in this work. Such models can certify diverse inputs, including messages from another blockchain, data from price feeds, reports of real-world events, and even AI agent outputs. In the case of cross-chain messaging, as illustrated in Figure~\ref{fig:existing_bridges}, the lifecycle of a message can be generalized into the following five stages:

\noindent \circnum{1} \textbf{Observation:}
An application initiates a cross-chain request by submitting a transaction on the source chain. Committee members observe the message and wait until it satisfies the confirmation policy, reducing the risk of inconsistency across chains (i.e., executing a target-chain action whose source transaction is later reverted by a reorganization). Confirmation policies vary in both type and granularity across bridges. CCIP~v1 and Axelar enforce fixed chain-level rules for all applications, based on the source chain's native finality or a pre-defined block depth. LayerZero v2 allows applications to customize block-depth thresholds for each lane, defined as a directed source-target chain pair. Wormhole and CCIP~v2 go further by supporting per-message confirmation rules. 
Once confirmed, each message carries a unique identifier for tracking and replay protection (i.e., preventing repeated execution of the same message).

\noindent\circnum{2} \textbf{Committee verification:}
Each validator in the committee checks observed messages against the configured rules and provides signed endorsements. Once the endorsement threshold is met, these signatures form a certificate. Bridges differ in how such verification is coordinated. Axelar records validator votes and coordinates signature collection on an intermediate blockchain, whereas CCIP~v1, Wormhole, LayerZero~v2, and CCIP~v2 perform verification off-chain. They also differ in verifier composability. CCIP~v1 (via a Decentralized Oracle Network, or DON) and Wormhole rely on a fixed, shared committee for all messages. In contrast, LayerZero~v2 allows applications to select required and optional Decentralized Verifier Networks (DVNs) and set an endorsement threshold for the optional DVNs. CCIP~v2 retains the default DON, but allows applications to require additional verifier networks.


\noindent \circnum{3} \textbf{Message delivery:}
Verification results can be submitted to the target chain either before message execution or as part of the execution transaction. Axelar, CCIP~v1, and LayerZero~v2 adopt the former approach.
CCIP~v1 first commits message batches, then executes each message with a proof of its inclusion in a committed batch. Axelar submits a single proof assembled from validator signatures collected on its coordination chain, whereas LayerZero~v2's DVNs independently submit their attestations for on-chain aggregation.
Other bridges, such as CCIP~v2 and Wormhole, instead combine verification proof submission and message execution within a single transaction on the target chain.
Verification results can also be accepted in a constrained order or out of order. CCIP~v1 enforces \emph{in-order verification} at the batch level, where a later batch cannot be committed until all preceding ones have been committed. In contrast, LayerZero~v2, Wormhole, CCIP~v2, and Axelar allow \emph{out-of-order verification}, where a later message can be committed while an earlier one is still pending.



\noindent \circnum{4} \textbf{Target verification:}
The target chain maintains the verification configuration, which specifies the trusted verifier networks and the required endorsement conditions. Each submitted certificate is then validated under this configuration before the message is accepted for execution.

\noindent \circnum{5} \textbf{Execution:}
Once the message passes all on-chain checks, the target application is invoked to execute the message.

\newcommand{\brYes}{{\small\ding{51}}}
\newcommand{\brNo}{{\small\ding{55}}}
\newcommand{\brPartial}{\ensuremath{\bm{\triangle}}}

\vspace{-0.8em}
\subsection{Limitations of Existing Bridges}
\label{subsec:limitations}
Supporting diverse cross-chain applications requires accommodating different verification requirements and providing high runtime performance, yet existing bridges suffer from several architectural limitations as detailed below.

\noindent\textbf{Coarse-grained verification policies.} Even over the same cross-chain pair, applications can vary widely in their security and performance needs, requiring fine-grained customization of verification configurations such as committee membership, voting rules, and endorsement thresholds. However, existing bridges support customization only at a coarse granularity. Monolithic designs such as Axelar and Wormhole enforce a fixed, shared verifier network across all applications without individual tuning. While composable frameworks such as LayerZero~v2 and CCIP~v2 allow applications to select and combine existing verifier networks, applications still cannot tailor the internal configurations of those shared networks. Consequently, when no existing network fits their requirements, applications must either relax their security assumptions or deploy dedicated verifier infrastructure from scratch.

\noindent\textbf{Constrained runtime governance.} Cross-chain applications frequently need to evolve their verification policies at runtime as threat models or transaction values change. For instance, an application may need to rotate a compromised validator or tighten its endorsement threshold without interrupting active services. However, most deployed bridges centralize governance under the bridge operator, preventing individual applications from initiating independent updates. In protocol-wide networks such as Wormhole and Axelar, updating the verifier set requires global governance approval rather than independent application action. Even modular frameworks such as LayerZero, which allows custom verifier setups, provide no built-in mechanism to update those policies on the fly.
\noindent\textbf{Coupled verification and governance paths.} Cross-chain bridges handle both routine message verification and configuration updates such as committee reconfigurations, yet these operations impose conflicting coordination requirements. Routine verification only reads the active configuration and can proceed concurrently without global ordering. Conversely, configuration updates mutate shared state and require consistent ordering across all verifiers. Existing architectures couple both operations through a single path, forcing an undesired trade-off between performance and consistency. On-chain coordination models such as Axelar enforce strict ordering for configuration updates, but incur heavy consensus overhead on every routine message. Off-chain models adopted by CCIP and LayerZero eliminate this consensus bottleneck, yet lack native ordering guarantees to synchronize governance changes reliably across verifiers.


\noindent\textbf{Enforced trust in additional chains.} Cross-chain communication inherently operates within the trust boundary of the communicating source and target chains, both of which already provide strong ordering and finality guarantees. Coordinating configuration updates on-chain requires only these properties to order configuration changes consistently. However, existing on-chain coordination bridges such as Axelar bind governance to an external intermediate blockchain, forcing applications to trust an additional consensus implementation and validator set. This design unnecessarily expands the failure domain beyond the communicating chain pair. If the intermediate chain stalls or is compromised, configuration updates can halt or become corrupted even while both the source and target chains remain correct.

\noindent\textbf{Serialized message processing and unbounded replay-protection state.} Preventing replay attacks requires the target chain to track which cross-chain messages have already been processed. One common approach assigns sequential nonces to messages and maintains a single monotonic counter on-chain. While this achieves constant storage overhead, it introduces sequential dependencies among otherwise independent messages. For example, CCIP~v1 enforces ordering constraints at the batch commitment level, causing head-of-line blocking when earlier deliveries stall. Another approach, adopted by CCIP~v2~\cite{ccip-offramp-2} and Axelar~\cite{axelar-amplifier-gateway}, stores a separate on-chain record for each processed message. Although this allows concurrent message processing, the record grows linearly with the number of processed messages, forcing a trade-off between concurrency and bounded replay-protection state. 

%% file: sec_overview.tex
\section{Design Overview}
\label{sec:overview}


To address these limitations, we propose NEAT, a decentralized cross-chain bridge protocol that combines application-governed verification with efficient message delivery. At a high level, NEAT's design is centered around five pillars:

\noindent (P1) \textbf{Customizability}. Applications sharing a lane can specify their verification instances independently, including committee members, endorsement thresholds, and verification rules.

\noindent (P2) \textbf{Autonomy}. Applications can evolve the configuration of their verification instances at runtime without requiring approval from an external bridge operator.

\noindent (P3) \textbf{Decoupling}. Ordinary cross-chain messages and verification instance reconfiguration messages should follow separate execution paths to avoid per-message coordination overhead.

\noindent (P4) \textbf{Portability}. Applications can host governance for their verification instances on any blockchain that provides ordering and finality, including the source or target chain.

\noindent (P5) \textbf{Efficiency}. Independent messages can be processed concurrently without head-of-line blocking, while maintaining bounded replay-protection state on the target chain.

\begin{table}[t]
    \centering
    \caption{Comparison of design pillars across
    existing bridges and NEAT.}
    \vspace{-0.5em}
    \label{tab:bridge-comparison}

    \scriptsize
    \setlength{\tabcolsep}{2pt}
    \renewcommand{\arraystretch}{1.2}

    \begin{tabularx}{\linewidth}{
        >{\raggedright\arraybackslash}p{0.16\linewidth}
        *{5}{>{\centering\arraybackslash}X}
    }
        \toprule
        \textbf{Property}
            & \shortstack{\textbf{CCIP v1}}
            & \shortstack{\textbf{CCIP v2}}
            & \textbf{Axelar}
            & \textbf{LayerZero}
            & \textbf{NEAT} \\
        \midrule

        \textit{Customizability}
            & \brNo & \brYes$^*$ & \brNo & \brYes$^*$ & \brYes \\

        \textit{Autonomy}
            & \brNo & \brYes$^*$ & \brNo & \brYes$^*$ & \brYes \\

        \textit{Efficiency}
            & \brNo & \brNo & \brNo & \brNo & \brYes \\

        \textit{Decoupling}
            & \brNo & \brYes$^*$  & \brNo & \brYes$^*$ & \brYes \\

        \textit{Portability}
            & -- & -- & \brNo & -- & \brYes \\

        \bottomrule
    \end{tabularx}

    \par\vspace{3pt}
    \begin{minipage}{\linewidth}
        \scriptsize
        --: Not applicable.
        $^*$: supported with additional implementation and deployment costs.
    \end{minipage}
\end{table}

Table~\ref{tab:bridge-comparison} summarizes how these design choices distinguish NEAT from existing cross-chain bridges. In NEAT, normal cross-chain messages and verification instance updates use the same certification procedure: committee members validate each request and return signatures, which a proposer assembles into a certificate once the endorsement threshold is met. These operations differ in their coordination requirements. Normal message certification only reads the active configuration, allowing independent messages to be certified concurrently off-chain along NEAT's \textit{steady path}. The resulting certificates are submitted directly to the target chain. In contrast, verification instance updates modify the shared configuration and require consistent ordering. NEAT therefore orders these updates on a governance chain along the \textit{reconfiguration path}, synchronizing the resulting configuration across committee members and the target chain. 

To enable efficient message processing, NEAT binds each certificate to an epoch and a fresh nonce. Each epoch is associated with a bounded set of nonces. To prevent replay attacks, the target chain maintains a set of executed nonces for the active epoch and rejects certificates whose nonces already appear in the set. As nonces impose no sequential ordering, independent messages can be processed concurrently. When the nonce set reaches its configured maximum capacity, NEAT rolls over to a new epoch and clears the set. Certificates from prior epochs are no longer accepted, allowing NEAT to safely reclaim replay-protection state and keep it bounded.

\subsection{Example Walkthrough}
\begin{figure}[t]
    \centering
    \includegraphics[width=\columnwidth,trim=0 0 0 0,clip]{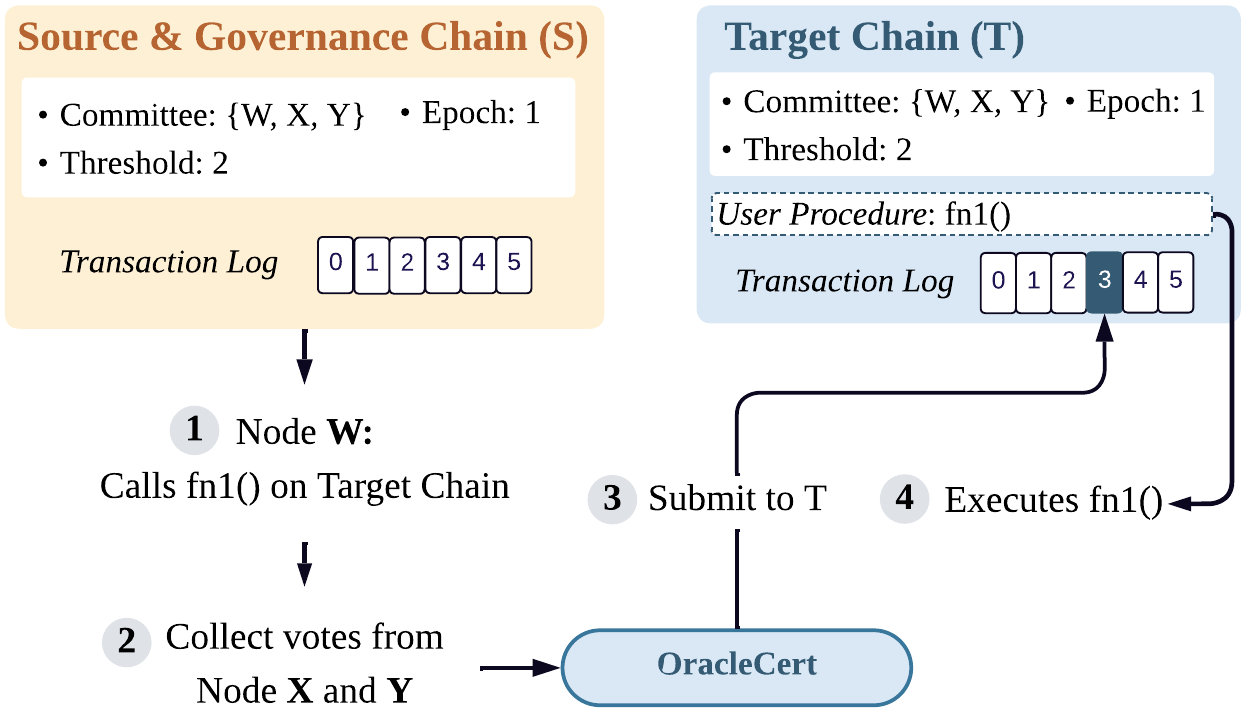}
    \setlength{\abovecaptionskip}{-5pt}
    \caption{An example of NEAT's steady path. The proposer collects committee signatures off-chain and submits the certificate to the target chain.}
    \label{fig:steady}
\end{figure}

\begin{figure}[!t]
    \centering
    \includegraphics[width=0.9\linewidth]{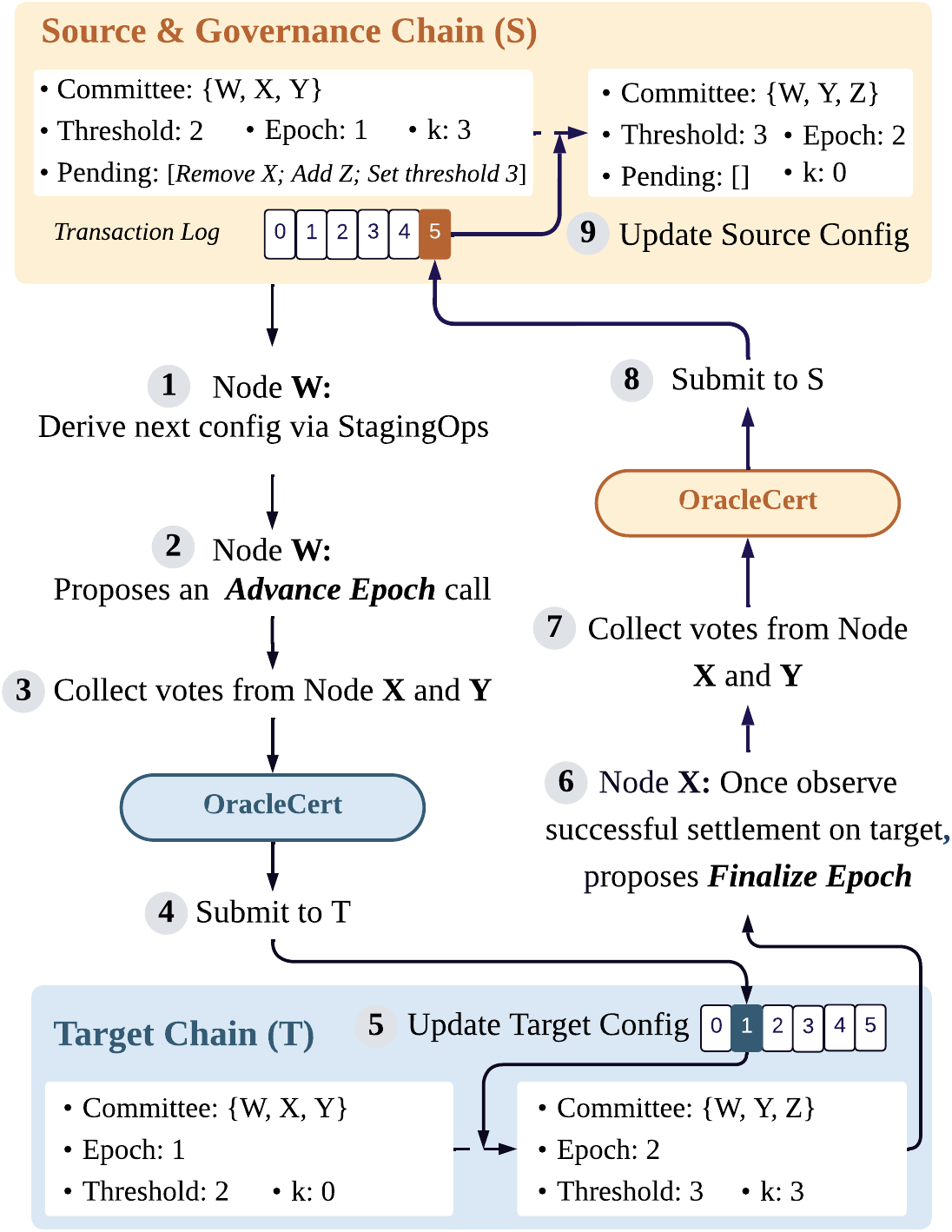}
    \setlength{\abovecaptionskip}{1pt}
    \caption{An example of NEAT's reconfiguration path. The new configuration is first activated on the target chain and subsequently synchronized on the source (governance) chain.}
    \label{fig:reconfiguration}
\end{figure}

\vspace{-0.5em}
\label{subsec:workflows}
Figures~\ref{fig:steady} and~\ref{fig:reconfiguration} illustrate how NEAT works along the steady and reconfiguration paths. Consider a verification instance from source chain $S$ to target chain $T$, with $S$ also serving as the governance chain. 
Both chains maintain the instance's active configuration, including committee members, endorsement threshold, and epoch number. $S$ additionally records pending configuration updates, while $T$ tracks consumed nonces for replay protection. 
Initially, both chains maintain the same configuration at epoch 1 with committee $\{W,X,Y\}$ and the endorsement threshold of 2.

\noindent\textbf{Steady path (Figure~\ref{fig:steady}).}
A \textit{call} requests the invocation of a function on the target chain and specifies its input arguments. Suppose a finalized event on $S$ triggers a call to $\mathrm{fn1}()$ on the target chain. Under the active configuration at epoch 1, an off-chain proposer $W$ attaches a fresh nonce to the call and broadcasts a certification request to the committee.
Members $X$ and $Y$ independently validate the request against the instance's verification rule and return their signatures. Upon collecting two valid signatures, $W$ assembles a certificate and submits it directly to $T$. 
Once the certificate is sequenced on $T$, it verifies the certificate against its local active configuration to confirm that the call has been endorsed by enough committee members and checks that the nonce has not been consumed. It then executes the call and records the nonce.

\noindent \textbf{Reconfiguration path (Figure~\ref{fig:reconfiguration}).}
Suppose the application decides to replace committee member $X$ with $Z$ and increase the endorsement threshold from 2 to 3. The corresponding configuration changes are first staged on $S$ as pending updates. NEAT applies these updates through two phases.

\noindent\textit{Phase 1: Target activation.}
Proposer $W$ reads the pending updates from $S$ and constructs a new configuration with committee $\{W,Y,Z\}$ and threshold 3. Members of the current committee $\{W,X,Y\}$ validate the proposed changes and authorize the transition through the same certification mechanism used in the steady path.
$W$ then submits the resulting certificate to $T$. Once the certificate is sequenced on $T$, it advances to epoch 2 and activates the new configuration. It also resets the nonce set and invalidates stale certificates from epoch 1.

\noindent\textit{Phase 2: Source synchronization.}
Once $X$ observes the configuration change on $T$, it initiates another certification under the previous configuration to confirm the transition. The resulting certificate is then submitted to $S$. Once the certificate is sequenced on $S$, $S$ activates the new configuration and removes the applied updates. The instance now returns to the steady path under epoch~2, with committee $\{W,Y,Z\}$ and threshold~3.


%% file: sec_design.tex
\vspace{-0.9em}
\section{NEAT: The Protocol}
\vspace{-0.5em}

In this section, we present NEAT in detail. We first establish the system model and trust assumptions (\S\ref{subsec:system-model}), then formalize the core protocol design (\S\ref{subsec:design}).

\vspace{-0.9em}
\subsection{System Model and Assumptions}
\vspace{-0.4em}
\label{subsec:system-model}

\noindent\textbf{System model.}
NEAT separates three logical roles: data provision, governance, and execution. The data source provides inputs (e.g., calls, external data readings) to be certified. Governance maintains each verification committee's configuration and orders its updates, while the target verifies certificates and performs execution. We denote the chains hosting these roles as the source chain ($S$), governance chain ($\mathcal{G}$), and target chain ($T$). Their logical separation allows governance to run on the source chain ($\mathcal{G} = S$), on the target chain ($\mathcal{G} = T$), or on a dedicated third chain. Beyond cross-chain bridging, NEAT can serve as a same-chain computation oracle when all three roles share one chain ($S = \mathcal{G} = T$), for example, by computing average prices from on-chain trading history for users on the same chain.
Allowing off-chain data sources further extends NEAT to external data oracles with co-located governance and execution ($\mathcal{G} = T$), such as price feeds that bring external market prices on-chain. We illustrate the protocol using the canonical cross-chain bridge setup where the source chain also serves as the governance chain ($S = \mathcal{G}$), and calls are executed on a distinct target chain ($T \neq S$).

\noindent\textbf{Bridge abstraction and notation.}
NEAT allows each application to instantiate and govern its verification instance. Specifically, each application on source chain $S$ uses a user-defined namespace, called a \emph{topic} $x$. Within a topic $x$, the application can independently configure verification rules for each target chain $T$. Together, a source chain $S$, a topic $x$, and a target chain $T$ uniquely define a verification instance $s = (S, x, T)$.
Each instance $s$ evolves through discrete epochs $e \in \mathbb{N}$. In epoch $e$, the instance operates under an active configuration $\Gamma_s^e = (C_s^e, q_s^e, V_s^e)$, where $C_s^e$ is the set of off-chain committee members, $q_s^e$ is the endorsement threshold ($1 \le q_s^e \le \vert{}C_s^e\vert{}$), and $V_s^e$ is the verification rule defined by the application. The target chain maintains both $\Gamma_s^e$ and a set of consumed nonces $N_s^e$ for out-of-order replay protection in the current epoch. Within epoch $e$, a cross-chain message is modeled as a \textit{certified call} $m = (a, p)$. The header $a$ binds the call to the instance $s$ and proposer $i$. It also specifies the receiving endpoint, epoch, and configuration hash, and carries a fresh nonce for replay protection. The payload $p$ specifies the application method and its arguments. Committee members in $C_s^e$ evaluate $V_s^e$ off-chain, and a proposer aggregates the signatures into a certificate $\sigma_m$ when there are at least $q_s^e$ approval votes.

\noindent\textbf{Trust and network assumptions.}
We assume a computationally bounded adversary that cannot forge honest nodes' signatures or find collisions in $H$. The underlying blockchains ($S$, $T$, and $\mathcal{G}$) guarantee safety and liveness: finalized states are immutable and consistent across honest observers, and valid transactions are eventually finalized.
We further assume that each verification instance $s$ is initialized by a trusted party that specifies $\Gamma_s^1$ on $S$ and registers its hash on $T$.
Without this root of trust, an adversary could initialize a committee under its control, manipulate subsequent reconfigurations, and authorize arbitrary calls across epochs.

\vspace{-0.8em}
\subsection{Core Protocol Design}
\vspace{-0.1em}
\label{subsec:design}

\input{algo_structure}

\input{algo_source_primitives}

\input{algo_source_protocol}

\input{algo_target_protocol}

We now present the NEAT protocol under a verification instance $s = (S, x, T)$ through Algorithms~\ref{alg:structures}--\ref{alg:target_protocol}.

\noindent\textbf{Protocol state and helper functions.}
NEAT strictly separates on-chain state $[G]$ from off-chain state $[L]$ (Algorithm~\ref{alg:structures}). $[G]$ comprises $S_s$ on $S$ and $T_s$ on $T$, both updated deterministically via the underlying blockchains. In $[L]$, each committee member $i$ maintains temporary voting data and a local copy $\widehat{S}_{s,i}$ of $S_s$, refreshed from the latest observed source state before each request (Algorithm~\ref{alg:source_protocol}, Line~1). Off-chain procedures read $[G]$ but cannot modify it directly. Instead, they must submit a transaction via \textit{SubmitOnChain} to trigger an on-chain state transition.  $S_s.\mathit{pending}$ maintains an ordered list of unapplied configuration updates. Both $S_s$ and $T_s$ start at epoch 0 with the empty configuration $\mathit{initConfig}$. During trusted initialization, the designated initializer sets $S_s.\mathit{pending}$ to the initial updates $[u_1,\ldots,u_n]$ and registers the resulting configuration hash as $\mathit{initHash}$ on $T$ (Algorithm~\ref{alg:structures}, Lines~1--5). Upon observing initialization on $S$, a proposer invokes \textit{AdvanceEpoch} to initiate the transition to epoch 1 (Algorithm~\ref{alg:source_protocol}, Lines~2--3). The application can subsequently append configuration updates to $S_s.\mathit{pending}$ through transactions on $S$. Each reconfiguration message specifies $k$, the number of pending updates used to derive the next configuration. $T$ records $k$ to ensure that it applies the same prefix of pending updates as $S$.

\noindent\textbf{Concurrent off-chain verification on the steady path.}
On the steady path, $S_s$ and $T_s$ share the same active epoch $e>0$ and configuration $\Gamma_s^e$.
For each cross-chain call, the proposer $i \in C_s^e$ constructs message $m$ with header $a$ and payload $p$, and broadcasts it to the committee (Algorithm~\ref{alg:source_protocol}, Lines~4--8).
Each member $j$ endorses $m$ only if the epoch and configuration hash match its local snapshot $\widehat{S}_{s,j}$ and $V_s^e(m)$ holds (Algorithm~\ref{alg:source-primitives}, Line~22).
Upon collecting $q_s^e$ endorsements, the proposer aggregates them into a certificate $\sigma_m$ and submits $(m,\sigma_m)$ to $T$.
Once $(m,\sigma_m)$ is sequenced, $T$ verifies the certificate against its active configuration and checks that nonce $n$ is unused in the current epoch.
If both checks pass, $T$ records the nonce in $T_s.N$ and executes $p$ (Algorithm~\ref{alg:target_protocol}, Lines~10--17).
With off-chain verification and target-side replay protection, ordinary calls require neither source-side ticket allocation nor per-message acknowledgment, leaving target-side execution as the only on-chain step on the steady path.


\noindent\textbf{Reconfiguration.}
A verification instance advances to a new epoch either to update $\Gamma_s^e$ or to reset the replay-protection state when $T_s.N$ reaches capacity. We describe the two-phase protocol for configuration updates. Pure epoch rollovers follow the same procedure with an unchanged configuration.

\noindent \textit{Phase~1: Advance the target epoch.}
A proposer $i$ reads its local snapshot $\widehat{S}_{s,i}$ and sets $k = |\widehat{S}_{s,i}.\mathit{pending}|$.
It uses \textit{Materialize} to compute the next configuration and constructs an $\mathit{AdvanceEpoch}$ proposal (Algorithm~\ref{alg:source_protocol}, Lines~9--15).
Committee members validate the proposal by independently reconstructing the configuration from the first $k$ pending updates in their local snapshots (Algorithm~\ref{alg:source-primitives}, Lines~10--16).
Since updates are ordered on $S$, a fixed prefix uniquely determines the proposed configuration as new updates arrive. Committee members that have observed at least $k$ entries can therefore validate the same proposal without blocking $S$ from appending subsequent updates.
The committee responsible for endorsing the proposal is selected by \textit{VoteConfig} (Algorithm~\ref{alg:structures}, Lines 7--8). At bootstrap (\(e=0\)), the initial committee signs its own activation. $T$ additionally verifies that the proposed configuration hash matches $T_s.\mathit{initHash}$. For subsequent transitions ($e>0$), the current committee endorses the proposed call. The proposer collects the required endorsements and submits $(m,\sigma_m)$ to $T$.
Upon acceptance, $T$ adopts the new epoch and configuration and records $T_s.k=k$.
Since advancing the epoch invalidates certificates from previous epochs, $T$ can safely reclaim replay-protection state and set $T_s.N$ to $\{a.\mathit{nonce}\}$ (Algorithm~\ref{alg:target_protocol}, Lines~3--9).



\noindent\textit{Phase~2: Finalize the source epoch.}
A proposer retrieves the target receipt $(e',h',k')=(T_s.e,H(T_s.\mathit{config}),T_s.k)$ via \textit{Fetch}.
It applies the first $k'$ pending updates to its local snapshot and proposes a \textit{FinalizeEpoch} call to $S$ if the resulting epoch and configuration hash match $(e',h')$ (Algorithm~\ref{alg:source_protocol}, Lines~16--24).
Committee members independently verify that $(e',h')$ matches both their locally reconstructed receipt and the receipt fetched from $T$ (Algorithm~\ref{alg:source-primitives}, Lines~17--21).
Once the call is sequenced, $S$ verifies the header and certificate under the configuration selected by \textit{VoteConfig} and checks the reconstructed configuration (Algorithm~\ref{alg:source_protocol}, Lines~28--34).
It then adopts the confirmed epoch and configuration and removes the first $k'$ entries from $S_s.\mathit{pending}$. 
Both $S$ and $T$ now agree on the same active configuration.


Within an epoch, ordinary calls require only one-way cross-chain communication from $S$ to $T$.
Since $S$ and $T$ independently maintain their active configurations, synchronizing an update requires at least one transaction per chain. More importantly, $S$ must wait until the update has settled on $T$ to prevent a rollback from leaving $S$ ahead of $T$, causing configuration divergence and thus stalling the protocol.
Together, these constraints require at least one cross-chain round trip for synchronizing an update.
NEAT achieves this optimum with \textit{AdvanceEpoch} on $T$ followed by \textit{FinalizeEpoch} on $S$.

%% file: algo_structure.tex
\begin{algorithm}[t]
\caption{State Space and Shared Primitives}
\label{alg:structures}
\begin{algorithmic}[1]
    \Statex Fix a verification instance $s {=} (S, x, T)$ with topic $x$ from source chain $S$ to target chain $T$.
    
    \Init{[$u_1, u_2, \ldots, u_n$]}
        \State $\mathrm{initConfig} \gets (C{=}\varnothing,\, q=0, V{=}\varnothing)$
        \State $\mathit{initHash} \gets H(\textit{Apply}(\mathit{initConfig},[u_1,\ldots,u_n]))$
    
        \Statex {\color{blue!50!black} $\triangleright$ \textbf{On-chain states}}
        \State $\mathrm{[G]}\ S_s \gets
            \{e{:}0,\ \mathrm{config}{:}\mathrm{initConfig},\
              \mathrm{pending}{:}[u_1, \ldots, u_n]\}$ 
        \State $\mathrm{[G]}\ T_s \gets
            \{e{:}0,\ \mathrm{config}{:}\mathrm{initConfig},\
              N{:}\varnothing,\ k{:}0,\ initHash\}$ 
    
        \Statex {\color{blue!50!black} $\triangleright$ \textbf{Local state at committee member $i$}}
        \State $[L]\ \widehat{S}_{s,i} \gets S_s$ \InlineComment{Local copy of finalized source state}
    \EndInit


    \Statex {\color{blue!50!black}\textbf{$\triangleright$ Shared Configuration Primitives}}
    \Procedure{VoteConfig}{\mathrm{state},\mathrm{next}}
        \State \Return $\mathrm{next}$ \textbf{if} $\mathrm{state}.e{=}0$, \textbf{else} $\mathrm{state}$.
    \EndProcedure

    \Procedure{Verify}{m, \sigma_m, C, q}
        \State $A \gets \{i \in C \mid \textit{VerifySign}_i(m, \textbf{true}, \sigma_m[i])\}$
        \State \Return $|A| \geq q \geq 1$
    \EndProcedure
    
\end{algorithmic}
\end{algorithm}

%% file: algo_source_primitives.tex
\begin{algorithm}[!t]
\caption{Source-side Primitives}\label{alg:source-primitives}
\begin{algorithmic}[1]
    \Statex $m{=}(a,p)$, $a{=}\mathrm{Header}(\mathrm{target},e,\mathrm{configHash}, \mathrm{nonce})$.

    \Statex {\color{blue!50!black}\textbf{$\triangleright$ Configuration (helper function)}}
    \Procedure{Materialize}{\mathrm{state},k}
        \State $\mathrm{next}.\mathrm{config}\gets \mathrm{Apply}(\mathrm{state}.\mathrm{config},\mathrm{state}.\mathrm{pending}[1..k])$
        \State $\mathrm{next}.e\gets\mathrm{state}.e+1$
        \State \Return $\mathrm{next}$
    \EndProcedure
    
    \Statex {\color{blue!50!black}\textbf{$\triangleright$ On-chain state interface ($[L] \leftrightarrow [G]$)}}
    \Procedure{SubmitOnChain}{m,\sigma_m}
        \State Submit $(m,\sigma_m)$ to chain $m.a.\mathrm{target}$. \InlineComment{write $[G]$}
    \EndProcedure
    
    \Procedure{Fetch}{s}
      \State \Return $(T_s.e,H(T_s.\mathrm{config}),T_s.k)$ at $T$. \InlineComment{read $[G]$ on $T$}
    \EndProcedure

    
    \Statex {\color{blue!50!black}\textbf{$\triangleright$ Member validation (reads $[G]$ on $T$ for $\mathrm{Finalize}$)}}
    \Procedure{Validate}{m}
        
        \If{$p$ is $\mathrm{Advance}(k,\mathrm{nextConfig})$}
            \State Check that the staged configuration is valid.
            \State $\mathrm{next}\gets{}$\textit{Materialize}$(\widehat S_{s,i},k)$
            \State $u\gets(a.e,a.h,\mathrm{nextConfig})$
            \State $\hat u\gets(\mathrm{next}.e,H(\mathrm{next}.\mathrm{config}), \mathrm{next}.\mathrm{config})$
            \State \Return $\hat u{=}u$
        \EndIf
        
        \If{$p$ is $\mathrm{Finalize}(s,r)$}
            \State $\mathrm{next}\gets{}$\textit{Materialize}$(\widehat S_{s,i},r.k)$
            \State $\hat r\gets(\mathrm{next}.e,H(\mathrm{next}.\mathrm{config}),r.k)$
            \State \Return $\hat r{=}r{=}{}$\textit{Fetch}$(s)$
        \EndIf
        
        \State \Return $a.e{=}\widehat S_{s,i}.e\land a.h{=}H(\widehat S_{s,i}.\mathrm{config})\land V_s^{\widehat S_{s,i}.e}(m)$
    \EndProcedure

    
    
    
\end{algorithmic}
\end{algorithm}

%% file: algo_source_protocol.tex
\begin{algorithm}[!t]
\caption{Source-side Protocol Logic}
\label{alg:source_protocol}
\begin{algorithmic}[1]

\Statex {\color{blue!50!black}\textbf{$\triangleright$
    On each proposal or validation request ($[G]\to[L]$)}}
\State $\widehat S_{s,i}\gets
    \text{latest finalized }S_s\text{ observed by }i$

\Statex {\color{blue!50!black}\textbf{$\triangleright$ Node $i$ as proposer}}
\Statex In each header below, $n$ denotes a fresh nonce.
\UponObserving{trusted initialization}{S} 
    \State \textit{AdvanceEpoch}() \InlineComment{bootstrap}
\EndUponObserving

\Procedure{OrdinaryCertifiedCall}{p}
    \State Require $\widehat S_{s,i}.e>0$.
    \State $a\gets\mathrm{Header}(T,\widehat S_{s,i}.e,H(\widehat S_{s,i}.\mathrm{config}),n)$
    \State $m\gets(a,p)$
    \State Certify $m$ under $\widehat S_{s,i}$ and submit $(m,\sigma_m)$ to $T$.
\EndProcedure

\Procedure{AdvanceEpoch}{ }
    \State $k\gets |\widehat S_{s,i}.\mathrm{pending}|$
    \State $\mathrm{next}\gets{}$\textit{Materialize}$(\widehat S_{s,i},k)$
    \State $\mathrm{signState}\gets{}$\textit{VoteConfig}$(\widehat S_{s,i},\mathrm{next})$
    \State $a\gets\mathrm{Header}(T,\mathrm{next}.e,H(\mathrm{next}.\mathrm{config}),n)$
    \State $m\gets(a,\mathrm{Advance}(k,\mathrm{next}.\mathrm{config}))$
    \State Certify $m$ under $\mathrm{signState}$ and submit $(m,\sigma_m)$ to $T$.
\EndProcedure

\Procedure{FinalizeEpoch}{ }
    \State $r \gets \textit{Fetch}(s)$ \InlineComment{read $[G]$ on $T$}

    \State $(e',h',k')\gets r$
    \State $\mathrm{next}\gets{}$\textit{Materialize}$(\widehat S_{s,i},k')$
    \State Require $(\mathrm{next}.e,H(\mathrm{next}.\mathrm{config})){=}(e',h')$.
    \State $\mathrm{signState}\gets{}$\textit{VoteConfig}$(\widehat S_{s,i},\mathrm{next})$
    \State $a\gets\mathrm{Header}(S,\mathrm{signState}.e, H(\mathrm{signState}.\mathrm{config}),n)$
    \State $m\gets(a,\mathrm{Finalize}(s,r))$
    \State Certify $m$ under $\mathrm{signState}$ and submit $(m,\sigma_m)$ to $S$.
\EndProcedure

\Statex {\color{blue!50!black}\textbf{$\triangleright$ Node $i$ as validator}}
\UponReceiving{\mathrm{ValidateRequest}(m)}
    \State $\mathrm{approval}\gets{}$\textit{Validate}$(m)$
    \State Reply with $(\mathrm{approval},\mathrm{Sign}_i(m,\mathrm{approval}))$.
\EndUponReceiving

\Statex {\color{blue!50!black}\textbf{$\triangleright$
    On-chain settlement on $S$ ($[G]$)}}
\UponSequencedOn{(m,\sigma_m)}{S}
    \State Read $(a,\textit{Finalize}(s,(e',h',k')))$ from $m$.
    \State $\mathrm{next} \gets \textit{Materialize}(S_s,k')$
    \State $v \gets \textit{VoteConfig}(S_s,\mathrm{next})$
    \State $(C,q) \gets v.\mathrm{config}$
    \State Require $\begin{aligned}[t]
        &\textit{Verify}(m,\sigma_m,C,q)
        \land (a.e,a.h){=}(v.e,H(v.\mathrm{config})) \\
        &\land\;(e',h') {=}
        (\mathrm{next}.e,H(\mathrm{next}.\mathrm{config})).
    \end{aligned}$
    \State Update $S_s$ to $\mathrm{next}$ and drop the first $k'$ pending updates.
\EndUponSequencedOn

\end{algorithmic}
\end{algorithm}

%% file: algo_target_protocol.tex
\begin{algorithm}[!t]
\caption{Target-side Protocol Logic}
\label{alg:target_protocol}
\begin{algorithmic}[1]
\Statex {\color{blue!50!black}\textbf{$\triangleright$ On-chain settlement on $T$ ($[G]$)}}
\UponSequencedOn{(m,\sigma_m)}{T}
  \State $(a,p)\gets m$
  \If{$p$ is $\mathrm{Advance}(k,\mathrm{nextConfig})$} \InlineComment{epoch transition}
    \State $(C,q)\gets\mathrm{nextConfig}$ if $T_s.e{=}0$, otherwise $T_s.\mathrm{config}$.
    \If{$a.e \neq T_s.e + 1 \lor a.h \neq H(\mathrm{nextConfig})\lor\; \neg\mathrm{Verify}$
        \Statex \hspace{\algorithmicindent}
        $(m, \sigma_m, C, q) \lor\; (T_s.e {=} 0 \land a.h \neq T_s.\mathrm{initHash})$}
        \State \Return
    \EndIf
    \State $(T_s.e,T_s.\mathrm{config},T_s.k)\gets(a.e,\mathrm{nextConfig},k)$
    \State $T_s.N\gets\{a.\mathrm{nonce}\}$
  \Else~\InlineComment{ordinary certified call}
    \State $(C,q)\gets T_s.\mathrm{config}$
    \If{$T_s.e{=}0 \lor a.e\ne T_s.e \lor a.h\ne H(T_s.\mathrm{config})$
        \Statex \hspace{\algorithmicindent}
        $\lor\ a.\mathrm{nonce}\in T_s.N \lor \neg\textit{Verify}(m,\sigma_m,C,q)$}
      \State \Return
    \EndIf
    \State $T_s.N\gets T_s.N\cup\{a.\mathrm{nonce}\}$
    \State Deliver $p$ for execution.
  \EndIf
\EndUponSequencedOn
\end{algorithmic}
\end{algorithm}


%% file: sec_proof.tex
\vspace{-1.2em}
\section{Correctness Analysis}
\vspace{-0.7em}
\label{sec:analysis}

For each active configuration $\Gamma_s^e$, we assume a satisfiable verification rule $V_s^e$ and at most $f_s^e$ Byzantine members in $C_s^e$, with the remaining members honest and responsive.
Under this fault bound, the endorsement threshold $q_s^e$ satisfies $f_s^e < q_s^e \le |C_s^e| - f_s^e$. The lower bound prevents Byzantine members from forging certificates on their own, while the upper bound ensures that honest and responsive members can always form a quorum. To tolerate faulty proposers, we consider timeout-based round-robin proposer rotation and assume eventual synchrony among honest committee members.
\vspace{-1.0em}
\subsection{Safety}
\vspace{-0.3em}

\label{subsec:safety}


\begin{definition}[Safety]
\label{def:safety}
An instance $s = (S, x, T)$ is safe if both properties hold:
\begin{itemize}[
        leftmargin=1em,
        rightmargin=0pt,
        itemsep=1pt,
        topsep=1pt,
        parsep=0pt,
        partopsep=0pt
    ]
    \item \textbf{Validity}: \textit{Every ordinary call executed by $T$ in epoch $e$ satisfies the application-defined rule $V_s^e$, and every epoch transition satisfies the protocol-defined reconfiguration rules.}
    \item \textbf{Consistency}: \textit{Target $T$ executes each tuple $(s, e, \mathit{nonce})$ at most once, so any two executed calls $m_1$ and $m_2$ sharing $(s, e, \mathit{nonce})$ satisfy $m_1 = m_2$.}
\end{itemize}
\end{definition}

\begin{theorem}[Safety]
\label{thm:safety}
NEAT satisfies Safety (Definition~\ref{def:safety})
for every correctly initialized verification instance.
\end{theorem}

\begin{proof}
For \emph{validity}, at bootstrap ($e=0$), \(T\) checks the proposed configuration against the hash registered during trusted initialization. By the collision resistance of \(H\), an adversary cannot substitute an unauthorized configuration.
Under each active $\Gamma_s^e$ with $e > 0$, every accepted certificate requires $q_s^e > f_s^e$ distinct endorsements from the authorizing committee, including at least one honest endorsement. For an ordinary call, an honest member signs only if the call satisfies $V_s^e$. For an epoch transition, an honest member signs only if the call satisfies the protocol-defined reconfiguration rules, such as ensuring that the proposed configuration matches the corresponding pending updates. 
Consequently, every accepted call satisfies its corresponding verification rule.
For \emph{consistency}, within each epoch, $T$ rejects previously consumed nonces and records each accepted nonce. Across epochs, $T$ requires $a.e=T_s.e$ for ordinary calls and $a.e=T_s.e+1$ for epoch transitions. Since epochs increase monotonically, stale certificates remain invalid even after $T_s.N$ is reset.
\end{proof}

\vspace{-1.0em}
\subsection{Liveness}
\vspace{-0.2em}
\label{subsec:liveness}

Since $T$ advances before $S$, the two chains may temporarily operate in different epochs. NEAT bounds this divergence to one epoch, a property we refer to as \emph{strong synchronization}.

\begin{theorem}[Strong Synchronization]
\label{thm:strong-sync}
For any instance $s$, the finalized epochs $E_s$ on $S$ and $E_t$ on $T$ satisfy $E_t \in \{E_s,E_s+1\}$.
\end{theorem}

\begin{proof}
We proceed by induction on settled state transitions. Initially, $E_s = E_t = 0$, so the invariant holds. Assume $E_t \in \{E_s, E_s + 1\}$ holds in the current settled state.

\noindent \emph{Target epoch advance.}
Honest committee members only endorse transitions to the next epoch of their observed source state. Since the observed epoch cannot exceed $E_s$, a valid certificate can authorize at most epoch $E_s + 1$.
Since $T$ only accepts a transition to epoch $E_t + 1$, a successful advance requires $E_t \leq E_s$. By the induction hypothesis, this is possible only when $E_t = E_s$.
After the transition, $E'_s = E_s$ and $E'_t = E_t + 1 = E'_s + 1$.

\noindent \emph{Source epoch finalization.}
A successful finalization requires a receipt showing that $T$ has reached epoch $E_s + 1$.
By the monotonicity of the epoch and the induction hypothesis, $E_t = E_s + 1$. After finalization, $E'_s = E_s + 1$ and $E'_t = E_t = E'_s$.

\noindent \emph{Ordinary calls.}
Ordinary calls modify neither epoch, so $E'_s = E_s$ and $E'_t = E_t$. The invariant is preserved.
\end{proof}



\begin{theorem}[Liveness]
\label{thm:liveness}
Every valid epoch transition eventually completes. Every ordinary call that remains valid and is retried eventually executes on $T$, provided that only finitely many epoch transitions interrupt its retries.
\end{theorem}

\begin{proof}
\emph{Proposer progress.}
After network stabilization, sufficiently long timeouts ensure that round-robin rotation reaches an honest proposer within $f_s^e$ timeouts. Since $q_s^e \leq |C_s^e|-f_s^e$, honest members suffice to certify a valid proposal.

\noindent \emph{Reconfiguration liveness.}
By proposer progress and target-chain liveness, a valid advance eventually settles on $T$, yielding $E_t=E_s+1$. By Theorem~\ref{thm:strong-sync}, $T$ cannot advance again before $S$ finalizes, so the target receipt remains stable. The committee can therefore certify the finalization request, and source-chain liveness ensures its settlement, restoring $E_s=E_t$.

\noindent \emph{Steady-path liveness.}
When $E_s=E_t$, proposer progress ensures that a valid ordinary call is certified and submitted to $T$.
If an epoch transition invalidates its certificate, reconfiguration liveness will restore synchronization, allowing recertification under the new configuration.
After the last such interruption, target-chain liveness ensures eventual execution.
\end{proof}

Each application is responsible for ensuring that its configuration $\Gamma_s^e$ satisfies the assumptions underlying NEAT's protocol-level guarantees. Specifically, safety requires a trustworthy committee $C_s^e$, an appropriate endorsement threshold $q_s^e$, and a sound verification rule $V_s^e$, while liveness requires a responsive quorum and a satisfiable rule.
As with existing customizable bridges such as LayerZero~\cite{layerzero}, improper configurations may prevent protocol progress.

%% file: sec_application.tex

\vspace{-0.8em}
\section{Applications of NEAT}
\vspace{-0.3em}
\label{sec:application}
We next describe typical applications supported by NEAT.


\noindent\textbf{Cross-chain token transfers.}
In lock-and-mint transfers~\cite{zamyatin2019xclaim,xie2022zkbridge,sp24sok}, a user escrows tokens on $S$ to authorize a distinct mint operation for a recipient on $T$. Under a continuous stream of deposits, high-throughput bridges must settle transfers rapidly without stalling them behind governance bottlenecks or unrelated delayed redemptions. NEAT streamlines this process by certifying independent mint calls concurrently off-chain with unordered nonces and submitting certificates directly to $T$. A delayed certificate therefore does not block unrelated transfers, allowing them to be redeemed out of order. This capability also generalizes readily to other applications that require efficient and independent mapping of finalized events to remote operations~\cite{liu2019hyperservice,cheng2026furion}.

\noindent\textbf{Cross-chain governance.}
Cross-chain governance applications rely on decisions finalized on one chain to authorize contract changes on another~\cite{uniswap-governance,wormhole-multigov,axelar-governance}. Since such operations usually carry high security stakes, applications demand endorsement policies commensurate with their specific security expectations that may also adapt over time. NEAT serves as a native cross-chain governance workflow through committee reconfiguration, enabling applications to manage certifying committees and thresholds on $\mathcal{G}$ and enforce them on $T$. Applications can further extend this interface to arbitrary DAO decisions via custom verification rules, allowing DAOs to rotate committees autonomously while preserving native proposal-execution interfaces across tasks.

\noindent\textbf{Off-chain data oracles.}
Beyond certifying events from remote blockchains, NEAT also supports off-chain data sources by co-locating governance and execution on $T$ while keeping data observation off-chain. Raw external observations, such as asset prices or real-world events~\cite{zhai2026validity,madathil2023cryptographic}, cannot serve directly as on-chain ground truth and vary widely in format across domains. NEAT addresses both challenges by enabling each application to configure dedicated committees and tailored validation rules that certify external facts off-chain.

As autonomous LLM agents gain wider adoption, agent-generated artifacts also emerge as a prominent class of off-chain data sources~\cite{hong2024metagpt,chen2026agentchain}. These model-driven outputs, which are inherently prone to errors and vary in structure to an even greater degree~\cite{debenedetti2024agentdojo}, require a similar certification process before smart contracts can reliably consume them on-chain. Through tailored off-chain checks and customizable endorsement policies, NEAT provides a principled mechanism to distill these outputs into a uniform, trustworthy certificate for target applications, supporting the integration of off-chain intelligence and on-chain deterministic execution.

%% file: sec_evaluation.tex
\vspace{-0.8em}
\section{Evaluation}
\vspace{-0.5em}

\label{sec:eval}

Our evaluation aims to answer the following questions:
\begin{enumerate}[
        leftmargin=1em,
        rightmargin=0pt,
        itemsep=2pt,
        topsep=1pt,
        parsep=0pt,
        partopsep=0pt
    ]
    \item \textbf{Measuring deployed bridges:} How to measure and fairly compare production bridge latency despite differences in confirmation policies and available timing data? (\S\ref{subsec:eval-setup})
    \item \textbf{Steady path performance:} How well does NEAT perform on the steady path compared with existing bridges? What accounts for the differences? (\S\ref{subsec:eval-performance})
    \item \textbf{Reconfiguration overhead:} How do epoch rollovers and committee reconfigurations affect ongoing traffic? (\S\ref{subsec:eval-reconfiguration})
    \item \textbf{Robustness:} How does NEAT perform under proposer failures and network disruptions? (\S\ref{subsec:eval-faulty})
\end{enumerate}

\vspace{-1.0em}
\subsection{Experimental Setup}
\label{subsec:eval-setup}

\noindent\textbf{Implementation.}
We implement NEAT in Rust, with application-defined verification functions compiled to WebAssembly~\cite{webassembly-core}. Proposers collect validator signatures via multicast RPC. Target verification contracts are implemented in Solidity for EVM-compatible chains using \texttt{ecrecover} over secp256k1~\cite{solidity-ecrecover}, and in Rust for Solana using the native Ed25519
precompile~\cite{solana-precompiles}. Validators monitor source-chain blocks and target-chain events over WebSocket subscriptions and RPC endpoints. Our source code is publicly available~\footnote{\url{https://anonymous.4open.science/r/NEAT-457D/}}.

\noindent\textbf{Testbed.}
We evaluate NEAT on a wide-area testbed spanning six Google Cloud regions and eight availability zones across North America, Europe, and Asia. The deployment consists of a 16-member committee hosted on dedicated \texttt{n2d-standard-4} virtual machines (4 vCPUs, 16~GB RAM). To capture realistic geographic latency, we distribute three members each in Iowa (\texttt{us-central1}), Oregon (\texttt{us-west1}), Frankfurt (\texttt{europe-west3}), and Hong Kong (\texttt{asia-east2}), alongside two members each in London (\texttt{europe-west2}) and Singapore (\texttt{asia-southeast1}). Each machine serves as a validator with a distinct cryptographic identity.


\noindent\textbf{Workloads.}
We drive NEAT using real native-asset transfers from six mainnets (Ethereum, Arbitrum, Base, BNB Chain, Avalanche, and Solana), encoding each transfer as a 256-byte application payload. We evaluate the prototype in two modes. In \emph{live mode}, the workloads are submitted to the source chains and monitored in newly finalized blocks to ensure a fair comparison with the production bridges (\S\ref{subsec:eval-performance}). In \emph{replay mode}, the recorded mainnet transfers are replayed at controllable request rates to evaluate latencies under epoch transition and fault tolerance scenarios (\S\ref{subsec:eval-reconfiguration}--\S\ref{subsec:eval-faulty}). In both modes, certified messages are submitted and verified live on the target chains.

\noindent\textbf{Baselines and measurement methodology.}
We compare NEAT against four production bridges, Axelar, LayerZero~v2, CCIP~v1, and CCIP~v2. Since different source chains achieve finality at  different speeds depending on their consensus protocols and bridges also apply varying finalization thresholds, source-chain observation delays can vary widely and dominate the raw end-to-end latency. We therefore exclude source-chain confirmation delay and measure latency from the point when a message satisfies the bridge's confirmation rule until its validity is verified and recorded on the target chain, without waiting for target finality. This isolates the latency of cross-chain certification and delivery. 


\begin{table}[!t]
\centering
\caption{Latency measurement across production bridges.}
\vspace{-0.8em}
\label{tab:bridge-alignment}
\begingroup
\scriptsize
\setlength{\tabcolsep}{2pt}
\renewcommand{\arraystretch}{1.0}
\begin{adjustbox}{max width=\columnwidth}
\begin{tabular}{@{}llllr@{}}
\toprule
Bridge & Start event ($t_{\mathrm{ready}}$) & End event ($t_{\mathrm{attest}}$) & Time range & Valid messages \\
\midrule
NEAT & Proposal init. & Target\ acceptance & Live mainnet & 2,976 \\
Axelar & \texttt{call\_confirm} & \texttt{approved} & 2026/01--2026/09$^{\dagger}$ & 100,623 \\
LZ v2 & \texttt{readiness} & \texttt{sealer} & 2024/01--2026/09 & 5,336,171 \\
CCIP v1 & Finality clock & \texttt{CommitReportAccepted} & 2024/01--2026/09$^{*}$ & 425,400 \\
CCIP v2 & Finality clock & \texttt{ExecutionStateChanged} & 2026/10--2026/11$^{*}$ & 7,323 \\
\bottomrule
\end{tabular}
\end{adjustbox}

\vspace{2pt}
\raggedright
$^{\dagger}$For Axelar, we only keep messages from 2026. Its latency improved sharply over time, with the Ethereum-target median falling from 484~s in 2024 to 200~s in 2025 and 41~s in 2026. Pooling earlier years would understate its current performance.\\
$^{*}$For CCIP, we restrict Base-source messages to 2025/07--2026/03 in CCIP~v1 and exclude all Base-source messages in CCIP~v2, whose collection window falls outside that range. Outside this period, our finality reconstruction yields a median latency of around 250~s. Inside this window, the median is 48~s and matches normal performance.\\
\endgroup
\end{table}

Table~\ref{tab:bridge-alignment} details the starting and ending boundaries for each bridge. Latency measurement begins once a source message satisfies finality rules. Axelar~\cite{axelarscan} and LayerZero~v2~\cite{layerzeroscan} directly expose this readiness timestamp in their public APIs, while NEAT logs when the proposer initiates certification upon source finality. Since the CCIP Explorer API~\cite{ccipexplorer} omits source-finality timestamps, we restrict CCIP samples to transfers that rely on the native finality defined by each source chain and reconstruct the start time accordingly. Measurement ends when the verification result is first included in a target-chain block. We focus our evaluation on latency rather than peak throughput since saturating production bridges on public mainnets incurs prohibitive transaction and service fees, making stress testing impractical. Per-message latency already reflects the protocol’s core processing efficiency. The evaluation datasets are publicly available.\footnote{\url{https://anonymous.4open.science/r/NEAT_dataset-CF7B/}}

\vspace{-0.5em}
\subsection{Steady Path Performance}
\vspace{-0.3em}

\label{subsec:eval-performance}

\begin{figure}[!t]
    \centering
    \begin{subfigure}[b]{\linewidth}
        \centering
        \includegraphics[width=\linewidth]{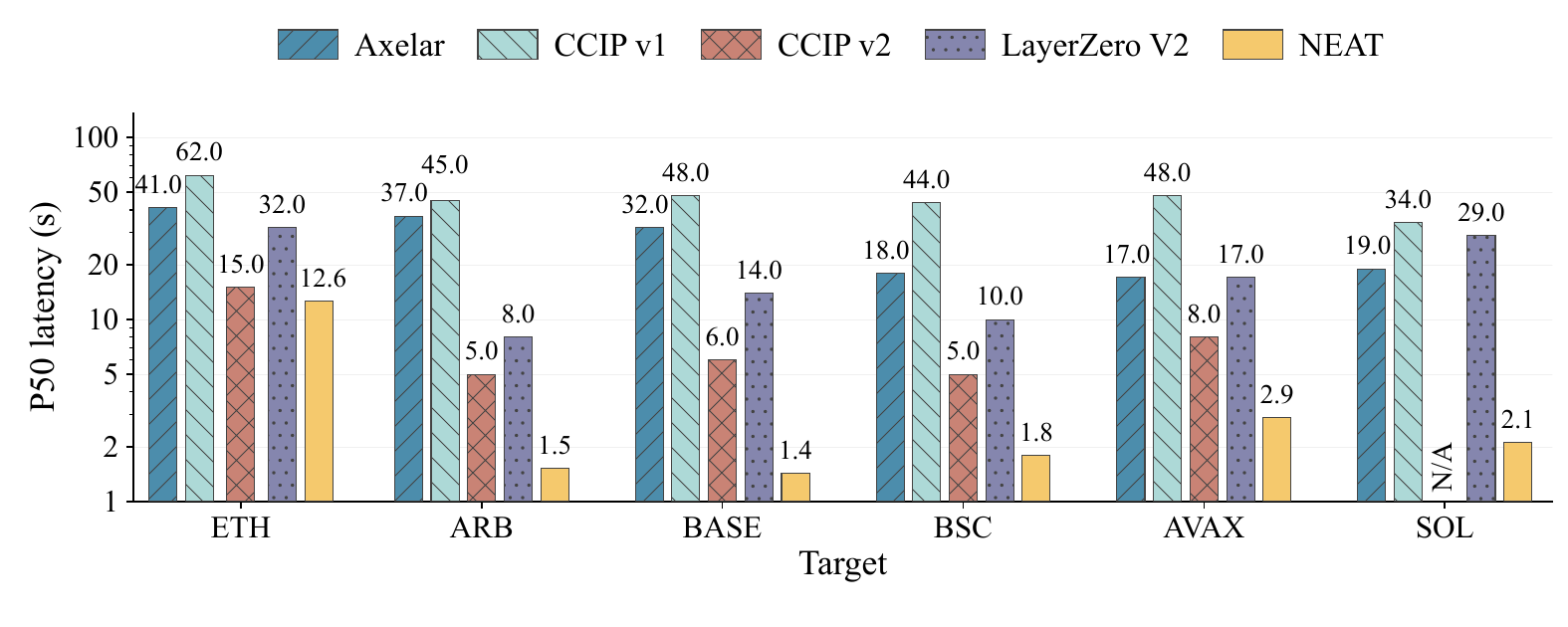}
        \caption{P50 latency per target chain}
        \label{fig:overall-p50}
    \end{subfigure}

    \vspace{0.1cm}

    \begin{subfigure}[b]{\linewidth}
        \centering
        \includegraphics[width=\linewidth]{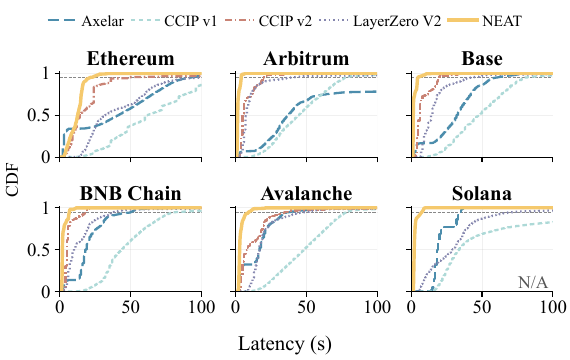}
        \caption{Latency CDFs (x-axis truncated at 100 s)}
        \label{fig:cdf}
    \end{subfigure}

    \caption{Latency distribution across six target chains.}
    \label{fig:latency}
\end{figure}

\noindent\textbf{Overall latency.}
We evaluate cross-chain messages across all 30 directed source-target pairs among the six blockchains and group the results by target chain. For each target chain, we aggregate messages from all available source chains.
Figure~\ref{fig:overall-p50} compares P50 latency on six target chains, and Figure~\ref{fig:cdf} plots the corresponding latency distributions truncated at 100~s. NEAT achieves median latencies of only 1.4--2.9~s on Arbitrum, Base, BNB Chain, Avalanche, and Solana, and 12.6~s on Ethereum. \textbf{CCIP~v1} relies on a sequential, batched commitment mechanism that incurs long batching delays and head-of-line blocking, leaving it $4.9\times$--$33.6\times$ slower than NEAT. \textbf{Axelar} adopts an on-chain coordination mechanism, routing validator votes through an intermediate blockchain for every message, where consensus and signature-collection overhead makes it $3.2\times$--$24.2\times$ slower than NEAT. \textbf{LayerZero~v2} and \textbf{CCIP~v2} move the verification of ordinary messages off-chain, yet requiring endorsement from all mandatory verifiers leaves them sensitive to stragglers and incurs $1.2\times$--$14.3\times$ higher median latency. By decoupling certification from governance and supporting flexible verification, NEAT achieves the lowest median latency in every target-chain group. Its CDF curves also rise steeply with concentrated latencies, whereas production bridges exhibit longer tails.

\begin{table}[t]
\centering
\scriptsize
\caption{Latency impact of verifier composition in
CCIP~v2. $n$ denotes the number of messages.}
\vspace{-0.8em}
\label{tab:ccip-ccv}
\setlength{\tabcolsep}{2.5pt}
\renewcommand{\arraystretch}{1.0}
\setlength{\aboverulesep}{1pt}
\setlength{\belowrulesep}{1pt}
\begin{tabular*}{\columnwidth}{@{\extracolsep{\fill}}llrrr@{}}
\toprule
Lane & CCV configuration & $n$ & P50 (s) & P95 (s) \\
\midrule
AVAX$\to$ETH & Committee-only & 148 & 19.0  & 33.7  \\
& + CCTP Verifier        & 91  & 19.0  & 36.0  \\
& + Unnamed CCV  & 32  & 158.5 & 204.7 \\
\addlinespace[1pt]
ETH$\to$AVAX & Committee-only & 142 & 6.0   & 20.0  \\
& + CCTP Verifier        & 55  & 20.0  & 37.0  \\
& + Unnamed CCV  & 15  & 7.0   & 98.8  \\
\bottomrule
\end{tabular*}
\end{table}


\noindent\textbf{Performance impact of verification customization.}
To support custom checks, CCIP~v2 allows applications to compose multiple Cross-Chain Verifiers (CCVs), forcing each message to wait for the slowest required attestation. Table~\ref{tab:ccip-ccv} compares messages requiring only the default 16-node committee with those requiring an additional CCV. One such CCV integrates Circle's Cross-Chain Transfer Protocol (CCTP) to verify USDC transfers using Circle's attestations. On Avalanche$\to$Ethereum, adding CCTP leaves the median unchanged at 19~s, whereas requiring an unnamed CCV raises it to 159~s. On Ethereum$\to$Avalanche, CCTP increases the median from 6~s to 20~s, while the unnamed CCV keeps the median near baseline at 7~s yet inflates P95 from 20~s to 99~s. 
Both NEAT and CCIP~v2 tolerate node-level stragglers through threshold-based verification. However, CCIP~v2 satisfies diverse application requirements by composing additional CCVs, each of which can become a new latency bottleneck if required. NEAT instead allows applications to tailor configuration within a single verification instance, avoiding additional dependencies on potentially slower verification networks.

\begin{figure}[t]
    \centering
    \includegraphics[width= 0.94\linewidth]{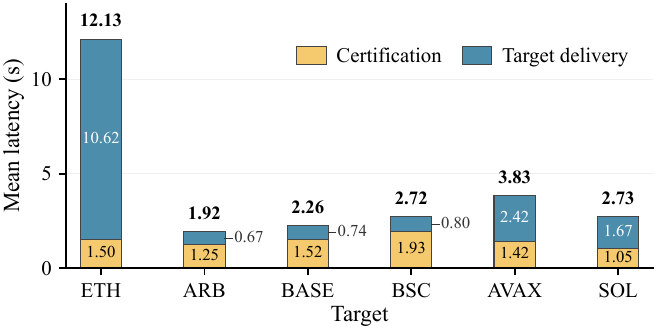}
    \caption{Decomposition of NEAT's latency.}
     \label{fig:decomposition}
\end{figure}


\noindent\textbf{Latency decomposition.} Figure~\ref{fig:decomposition} breaks down NEAT's mean latency into off-chain certification and on-chain delivery. Across all six targets, mean certification remains below 2.0~s, ranging from 1.1~s on Solana to 1.9~s on BNB Chain. This narrow span demonstrates the benefit of decoupling message certification from on-chain coordination. Differences in total cross-chain latency stem primarily from target on-chain delivery, which averages 0.7--0.8~s on Arbitrum and Base with BNB Chain, and 1.7--2.4~s on Solana and Avalanche. On Ethereum, delivery reaches 10.6~s out of 12.1~s total, accounting for 87.6\% of overall latency.

\vspace{-0.8em}
\subsection{Reconfiguration Performance}
\label{subsec:eval-reconfiguration}
We next evaluate how NEAT's reconfiguration affects message processing under continuous workloads. In both experiments, we replay recorded transfers at 5~messages/s from Avalanche to Base, with an epoch capacity of 200 messages.

\begin{figure}[!t]
    \centering
    \begin{subfigure}[t]{0.48\columnwidth}
        \centering
        \includegraphics[width=\linewidth]{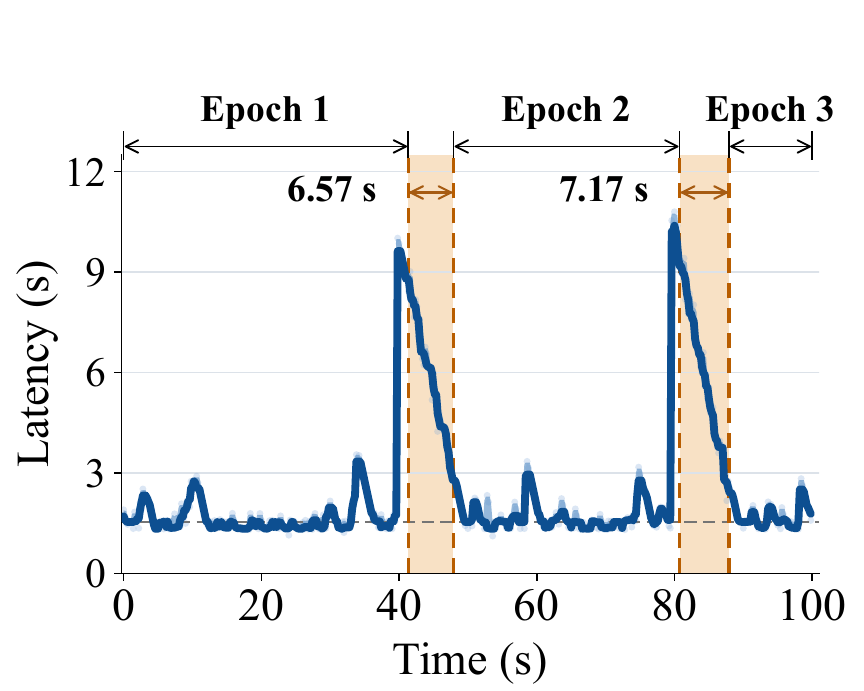}
        \caption{Epoch rollovers}
        \label{fig:reconfiguration_1}
    \end{subfigure}
    \hfill
    \begin{subfigure}[t]{0.48\columnwidth}
        \centering
        \includegraphics[width=\linewidth]{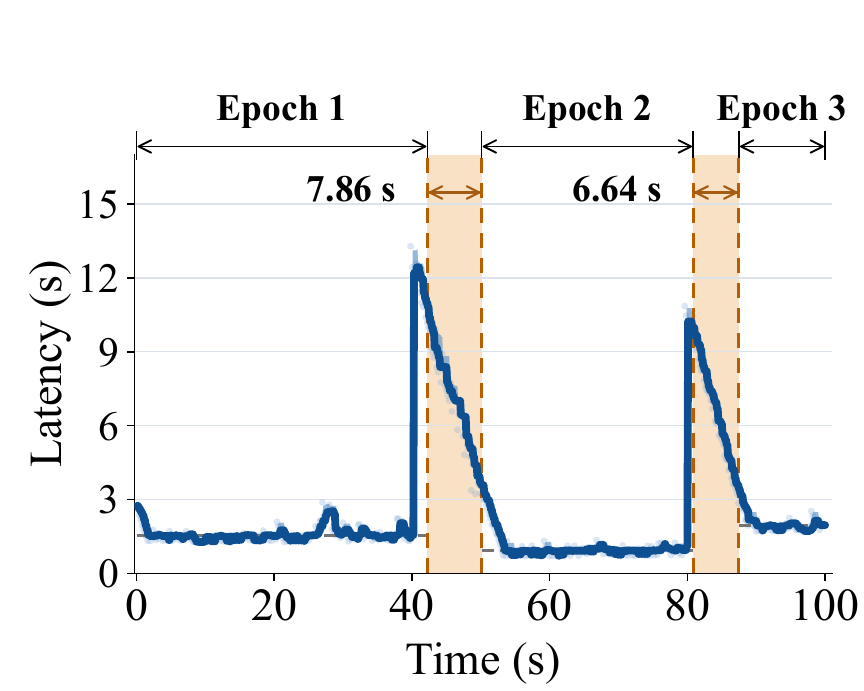}
        \caption{Committee reconfiguration}
        \label{fig:reconfiguration_2}
    \end{subfigure}
    \caption{Message latency during epoch transitions.}
    \label{fig:latency}
\end{figure}


\noindent\textbf{Epoch rollover.}
We first evaluate epoch rollovers without changing the committee configuration. Figure~\ref{fig:reconfiguration_1} plots median latency in 1-second sliding windows. Before the first transition, NEAT maintains a steady median latency of 1.5~s. At 40~s and 80~s, incoming traffic exhausts the 200-message epoch capacity and triggers an epoch rollover. The two shaded intervals mark these transitions which last 6.6~s and 7.2~s, respectively, measured from capacity exhaustion until normal processing resumes. Incoming requests queue temporarily until the source chain adopts the new epoch already active on the target chain, reaching a peak backlog of 42 messages and a maximum latency of 10.8~s. Once synchronization completes, latency rapidly returns to its steady-path level, with all messages finally verified and accepted. 


\noindent\textbf{Committee reconfiguration.} We next evaluate the overhead of committee reconfiguration in Figure~\ref{fig:reconfiguration_2}, starting from a 16-member committee with an endorsement threshold of 11. At 40~s and 80~s, two consecutive transitions first lower the threshold to 6 and then shrink the committee to 10 members across more distant regions with a threshold of 7. While the current epoch continues processing messages, each new configuration is staged on the source chain so committee members can synchronize in advance. Once the proposer initiates reconfiguration, the transition follows the same procedure as an epoch rollover. Consequently, the shaded transition windows last 7.9~s and 6.6~s, closely matching the rollover durations. These updates also shift steady-state latency across epochs. Lowering the threshold from 11 to 6 cuts median latency from 1.5~s to 0.9~s, whereas switching to the 10-member committee with a threshold of 7 raises it to 1.9~s. Applications can thus adjust committee composition and endorsement thresholds to balance latency and trust requirements.

\vspace{-0.8em}
\subsection{Faulty Scenarios}
\label{subsec:eval-faulty}
We evaluate NEAT's robustness under proposer failures and network disruptions using the same settings as in Section~\ref{subsec:eval-reconfiguration}.

\begin{figure}[t]
    \centering
    \includegraphics[width=\linewidth]{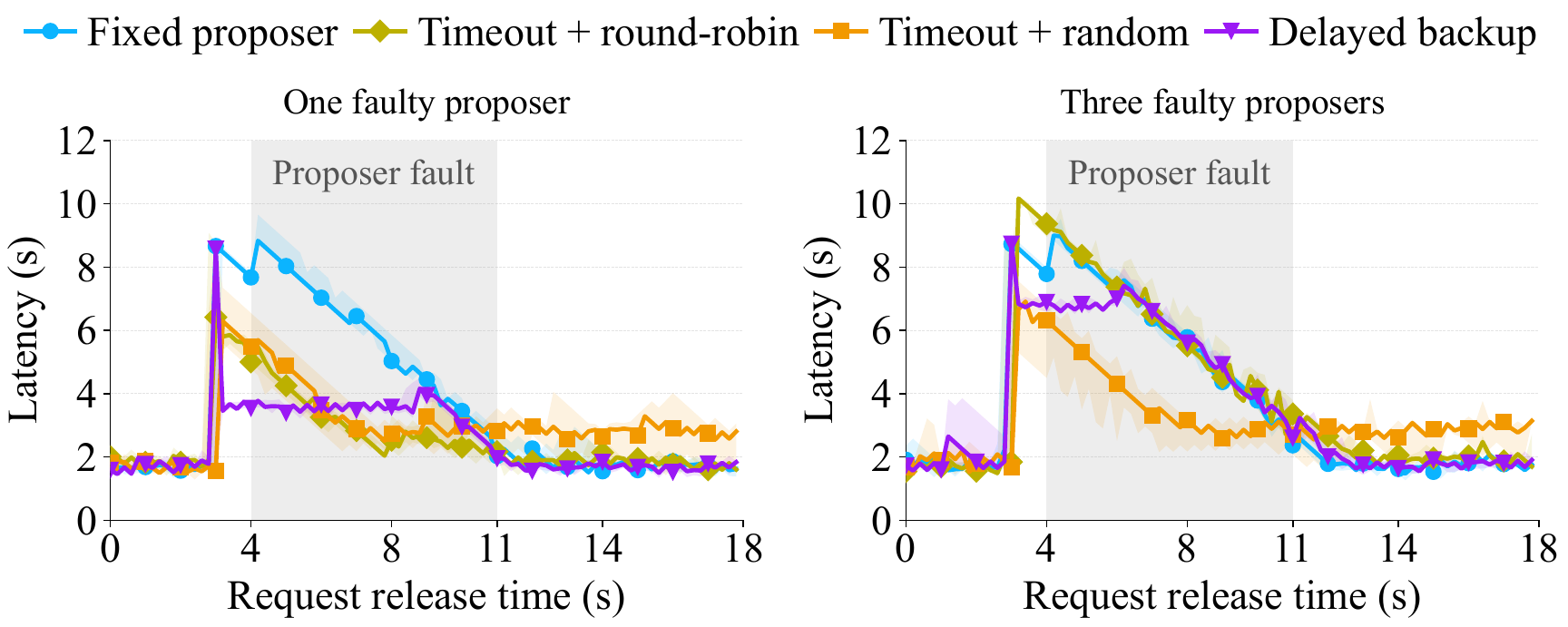}
    \caption{Message latency under one and three faulty proposers across four representative strategies. Background shading marks the fault window, while solid lines and translucent bands show medians and ranges across three runs.}
    \label{fig:proposer_faults}
\end{figure}

\noindent\textbf{Proposer failure.} Figure~\ref{fig:proposer_faults} evaluates four representative proposer-selection policies under two fault scenarios. The first disables only the initial proposer (node~1), while the second disables the first three proposers. \emph{Fixed proposer} assigns all requests to the initial proposer without switching, stalling arriving requests until the fault clears. \emph{Timeout + round-robin} and \emph{Timeout + random} switch proposers after a 3~s timeout in deterministic or random order, respectively. \emph{Delayed backup} starts at the initial proposer and launches an additional concurrent backup every 1.5~s until certified. Under a single faulty proposer, timeout switching cuts median latency during the fault window from 6.1~s (fixed) to 2.9~s (round-robin) and 3.1~s (random). Delayed backup incurs higher median latency (3.5~s) due to its initial 1.5~s wait for every request routed to the faulty proposer, yet achieves the lowest peak latency by avoiding the 3~s timeout. Under three faulty proposers, round-robin degrades to fixed-proposer performance by repeatedly switching into consecutive faulty nodes. Delayed backup shows comparable latency yet keeps peak latency well below both policies through frequent backups. In contrast, random switching reaches a healthy proposer on its first switch across all runs, achieving the lowest latency.

\vspace{-0.2em}
\begin{figure}[t]
    \centering
    \includegraphics[width=\linewidth]{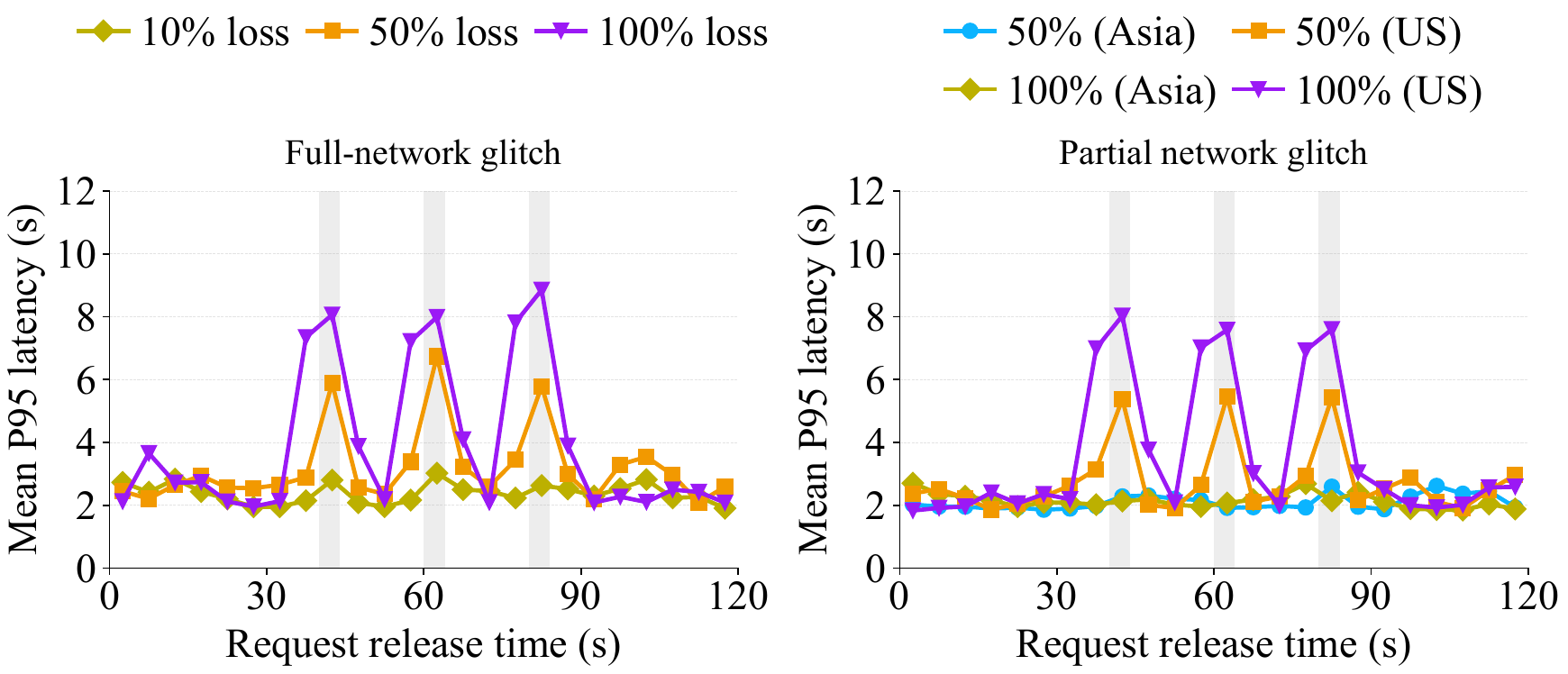}
    \caption{P95 message latency under full and regional network glitches. Shaded regions mark the fault window, with points showing mean P95 over 5~s windows across two runs.}
    \label{fig:network_faults}
\end{figure}


\noindent\textbf{Network failure.}
Figure~\ref{fig:network_faults} illustrates latency under network faults. During the fault window, we inject packet loss at rates of 10\%, 50\%, and 100\% across the committee network in the network-wide experiments, and at rates of 50\% and 100\% on links between a selected region (Asia or the US) and the rest of the network in the regional experiments. The impact of packet loss on tail latency depends on whether the proposer can reach an endorsement quorum over unaffected links. Under network-wide loss, P95 latency during the fault window rises from 2.8~s at 10\% loss to 6.1~s at 50\% loss, reaching 8.3~s under 100\% loss. Under regional faults, dropping all packets across the Asian boundary leaves the US-based proposer connected to all 11 members in the US and Europe, meeting the endorsement threshold and keeping P95 latency at 2.1~s. At the same 100\% loss across the US boundary, however, the proposer reaches only 6 US members and must wait for cross-region communication to resume, pushing P95 latency to 7.7~s. This indicates the importance of committee placement and endorsement thresholds for resilience to regional faults, both of which NEAT allows applications to customize.





%% file: sec_related.tex
\vspace{-0.3em}
\section{Related Work}
\vspace{-0.3em}



\noindent\textbf{Cross-RSM communication.}
Communication across replicated state machines (RSMs) arises in interacting replicated services~\cite{aksoy2019aegean} and sharded BFT systems~\cite{zamani2018rapidchain,amiri2021sharper}.
To reduce all-to-all messaging overhead, prior work explores structured topologies~\cite{gupta2020resilientdb} and formalizes cluster-sending complexity bounds~\cite{hellings2022fault}.
Recent work further develops general-purpose cross-RSM primitives. Picsou~\cite{osdi25picsou} introduces cross-cluster consistent broadcast (C3B) with cumulative quorum acknowledgments. XRBC~\cite{huang2025cross} extends reliable broadcast across consensus groups under different cryptographic assumptions.
These protocols all assume that replicas across RSMs can directly exchange messages and verify evidence of each other's committed states.
Conversely, independently operated blockchains execute in isolated environments, where on-chain contracts cannot interact with external validators or verify another chain's consensus state~\cite{zamyatin2021sok}.
The objective of cross-chain bridges is therefore to establish reliable and efficient communication across such isolated systems.

\noindent\textbf{Cross-chain execution.}
Early work on cross-chain execution primarily targets atomic asset swaps and coordinated state transitions~\cite{herlihy2018atomic,liu2019hyperservice,zakhary2019atomic}.
To improve execution concurrency, Avalon~\cite{cai2024enabling} introduces layered state commitments for serializable execution. Recent systems adopt multi-versioning and speculative execution to handle conflicting transactions~\cite{cheng2026furion,lv2026mvcx}.
However, these execution-layer optimizations rely on efficient underlying messaging. Even without state conflicts, existing bridges often serialize independent messages at the communication layer, introducing unnecessary waiting and head-of-line blocking~\cite{cai2024enabling}.

%% file: sec_conclusion.tex
\vspace{-0.3em}
\section{Conclusion}
\vspace{-0.5em}

This paper presents NEAT, a decentralized cross-chain certification protocol that combines self-governed verification with efficient message delivery. By isolating verification into per-application instances, NEAT empowers applications to customize and evolve policies at their discretion without global orchestration. Its path separation further decouples off-chain routine certification from on-chain governance ordering, while epoch-bounded concurrency control enables unordered message processing with bounded overhead. Evaluations across six mainnets and 30 chain pairs demonstrate that NEAT substantially reduces latency over state-of-the-art bridges while supporting flexible runtime reconfiguration.

%% file: _blockchain.bib
@misc{avalanche,
  author = {{Ava Labs}},
  title  = {Avalanche Platform},
  year   = {2020},
  howpublished    = {\url{https://www.avalabs.org/products/}},
}

@misc{arbitrum,
  author       = {{Offchain Labs}},
  title        = {{Arbitrum: Introduction}},
  howpublished = {\url{https://docs.arbitrum.io/get-started/arbitrum-introduction}},
}

@misc{base,
  author       = {{Base}},
  title        = {{Base Documentation}},
  howpublished = {\url{https://docs.base.org/get-started/base}},
}

@misc{webassembly-core,
  author       = {{World Wide Web Consortium}},
  title        = {{WebAssembly Core Specification}},
  year         = {2019},
  howpublished = {\url{https://www.w3.org/TR/2019/REC-wasm-core-1-20191205/}}
}

@misc{solidity-ecrecover,
  author       = {{Solidity}},
  title        = {{Solidity Documentation: Mathematical and Cryptographic Functions}},
  howpublished = {\url{https://docs.soliditylang.org/en/latest/units-and-global-variables.html#mathematical-and-cryptographic-functions}},
}

@misc{solana-precompiles,
  author       = {{Solana}},
  title        = {{Precompiled Programs}},
  howpublished = {\url{https://solana.com/docs/core/programs/precompiles}},
}

@inproceedings{liu2019hyperservice,
  author    = {Zhuotao Liu and Yangxi Yin and Chenren Xu and Hao Jin and Chen Qian and Matt Welsh},
  title     = {{HyperService}: Interoperability and Programmability Across Heterogeneous Blockchains},
  booktitle = {Proceedings of the 2019 ACM SIGSAC Conference on Computer and Communications Security (CCS'19)},
  year      = {2019},
  doi       = {10.1145/3319535.3354279}
}

@misc{uniswap-governance,
  author       = {{Uniswap Foundation}},
  title        = {{Uniswap v3} Deployment Process},
  howpublished = {Uniswap Foundation Governance Processes},
  url          = {https://github.com/uniswapfoundation/governance-processes/blob/main/v3-deployments/v3-deployment-process.md},
  note         = {Accessed November 12, 2026}
}

@misc{wormhole-multigov,
  author       = {{Wormhole Foundation}},
  title        = {{MultiGov} Architecture},
  howpublished = {Wormhole Documentation},
  url          = {https://wormhole.com/docs/products/multigov/concepts/architecture/},
  note         = {Accessed November 12, 2026}
}

@misc{axelar-governance,
  author       = {{Axelar}},
  title        = {{Axelar} Interchain Governance Orchestrator},
  howpublished = {Official GitHub Repository},
  url          = {https://github.com/axelarnetwork/interchain-governance-orchestrator},
  note         = {Accessed November 12, 2026}
}

@inproceedings{zhai2026validity,
  author    = {Di Zhai and Jiashuo Zhang and Jianbo Gao and
               Tianhao Liu and Tao Zhang and Jian Wang and Jiqiang Liu},
  title     = {Validity Is Not Enough: Uncovering the Security Pitfall
               in {Chainlink}'s Off-Chain Reporting Protocol},
  booktitle = {Network and Distributed System Security Symposium (NDSS)},
  year      = {2026},
  publisher = {Internet Society},
  doi       = {10.14722/ndss.2026.240458},
  url       = {https://www.ndss-symposium.org/wp-content/uploads/2026-f458-paper.pdf}
}

@inproceedings{madathil2023cryptographic,
  author    = {Varun Madathil and Sri Aravinda Krishnan Thyagarajan and
               Dimitrios Vasilopoulos and Lloyd Fournier and
               Giulio Malavolta and Pedro Moreno-Sanchez},
  title     = {Cryptographic Oracle-Based Conditional Payments},
  booktitle = {Network and Distributed System Security Symposium (NDSS)},
  year      = {2023},
  publisher = {Internet Society},
  doi       = {10.14722/ndss.2023.24024},
  url       = {https://www.ndss-symposium.org/wp-content/uploads/2023/02/ndss2023_f24_paper.pdf}
}

@inproceedings{hong2024metagpt,
  author    = {Sirui Hong and Mingchen Zhuge and Jonathan Chen and
               Xiawu Zheng and Yuheng Cheng and Jinlin Wang and
               Ceyao Zhang and Zili Wang and Steven Ka Shing Yau and
               Zijuan Lin and Liyang Zhou and Chenyu Ran and
               Lingfeng Xiao and Chenglin Wu and J{\"u}rgen Schmidhuber},
  title     = {{MetaGPT}: Meta Programming for A Multi-Agent
               Collaborative Framework},
  booktitle = {The Twelfth International Conference on Learning Representations},
  year      = {2024},
  url       = {https://openreview.net/forum?id=VtmBAGCN7o}
}

@article{chen2026agentchain,
  author  = {Bei Chen and Gaolei Li and Jun Wu and Jianhua Li and
             Mingzhe Chen and Jiacheng Wang},
  title   = {{AgentChain}: Blockchain-Empowered Multi-Agent Coordination
             for Trustworthy {LLM} Question-Answering Systems},
  journal = {IEEE Transactions on Dependable and Secure Computing (TDSC)},
  year    = {2026},
  volume  = {23},
  number  = {4},
  pages   = {8501--8518},
  doi     = {10.1109/TDSC.2026.3685256}
}

@inproceedings{debenedetti2024agentdojo,
  author    = {Edoardo Debenedetti and Jie Zhang and Mislav Balunovic and
               Luca Beurer-Kellner and Marc Fischer and Florian Tram{\`e}r},
  title     = {{AgentDojo}: A Dynamic Environment to Evaluate Prompt
               Injection Attacks and Defenses for {LLM} Agents},
  booktitle = {Advances in Neural Information Processing Systems (NIPS'24)},
  year      = {2024},
  volume    = {37},
  pages     = {82895--82920},
  publisher = {Curran Associates, Inc.},
  doi       = {10.52202/079017-2636},
  url       = {https://proceedings.neurips.cc/paper_files/paper/2024/hash/97091a5177d8dc64b1da8bf3e1f6fb54-Abstract-Datasets_and_Benchmarks_Track.html}
}

@inproceedings{ccs24rolling,
  author    = {Ferreira Torres, Christof and Mamuti, Albin and Weintraub, Ben and Nita-Rotaru, Cristina and Shinde, Shweta},
  title     = {Rolling in the Shadows: Analyzing the Extraction of {MEV} Across Layer-2 Rollups},
  booktitle = {Proceedings of the 2024 ACM SIGSAC Conference on Computer and Communications Security (CCS '24)},
  year      = {2024},
  pages     = {2591--2605},
  doi       = {10.1145/3658644.3690259}
}

@inproceedings{sp23sokdefi,
  author    = {Zhou, Liyi and Xiong, Xihan and Ernstberger, Jens and Chaliasos, Stefanos and Wang, Zhipeng and Wang, Ye and Qin, Kaihua and Wattenhofer, Roger and Song, Dawn and Gervais, Arthur},
  title     = {{SoK}: Decentralized Finance ({DeFi}) Attacks},
  booktitle = {2023 IEEE Symposium on Security and Privacy (SP)},
  year      = {2023},
  pages     = {2444--2461},
  doi       = {10.1109/SP46215.2023.10179435}
}

@inproceedings{usenix25vbe,
  author    = {F{\'a}brega, Andr{\'e}s and Zhao, Amy and Yu, Jay and Austgen, James and Allen, Sarah and Babel, Kushal and Kelkar, Mahimna and Juels, Ari},
  title     = {{Voting-Bloc} Entropy: A New Metric for {DAO} Decentralization},
  booktitle = {34th USENIX Security Symposium (USENIX Security 25)},
  year      = {2025},
  pages     = {1299--1318}
}

@article{tse25dao,
  author  = {Ma, Junjie and Jiang, Muhui and Jiang, Jinan and Luo, Xiapu and Hu, Yufeng and Zhou, Yajin and Wang, Qi and Zhang, Fengwei},
  title   = {Understanding Security Issues in the {DAO} Governance Process},
  journal = {IEEE Transactions on Software Engineering},
  year    = {2025},
  volume  = {51},
  number  = {4},
  pages   = {1188--1204},
  doi     = {10.1109/TSE.2025.3543280}
}

@inproceedings{fc24dao,
  author    = {Kitzler, Stefan and Balietti, Stefano and Saggese, Pietro and Haslhofer, Bernhard and Strohmaier, Markus},
  title     = {The Governance of Decentralized Autonomous Organizations: A Study of Contributors' Influence, Networks, and Shifts in Voting Power},
  booktitle = {Financial Cryptography and Data Security (FC 2024)},
  series    = {Lecture Notes in Computer Science},
  volume    = {14745},
  year      = {2025},
  doi       = {10.1007/978-3-031-78679-2_17}
}

@inproceedings{emnlp24cryptotrade,
  author    = {Li, Yuan and Luo, Bingqiao and Wang, Qian and Chen, Nuo and Liu, Xu and He, Bingsheng},
  title     = {{CryptoTrade}: A Reflective {LLM}-based Agent to Guide Zero-shot Cryptocurrency Trading},
  booktitle = {Proceedings of the 2024 Conference on Empirical Methods in Natural Language Processing (EMNLP 2024)},
  year      = {2024},
  pages     = {1094--1106},
  doi       = {10.18653/v1/2024.emnlp-main.63}
}

@inproceedings{www25hedgeagents,
  author    = {Li, Xiangyu and Zeng, Yawen and Xing, Xiaofen and Xu, Jin and Xu, Xiangmin},
  title     = {{HedgeAgents}: A Balanced-aware Multi-agent Financial Trading System},
  booktitle = {Companion Proceedings of the ACM Web Conference 2025 (WWW Companion '25)},
  year      = {2025},
  doi       = {10.1145/3701716.3715232},
  pages     = {296--305}
}

@inproceedings{iclr26timi,
  author    = {Song, Zifan and Song, Kaitao and Hu, Guosheng and Qi, Ding and Gao, Junyao and Wang, Xiaohua and Li, Dongsheng and Zhao, Cairong},
  title     = {Trade in Minutes! Rationality-Driven Agentic System for Quantitative Financial Trading},
  booktitle = {International Conference on Learning Representations (ICLR 2026)},
  year      = {2026}
}

@inproceedings{sp24sok,
  author    = {Augusto, Andr{\'e} and Belchior, Rafael and Correia, Miguel and Vasconcelos, Andr{\'e} and Zhang, Luyao and Hardjono, Thomas},
  title     = {{SoK}: Security and Privacy of Blockchain Interoperability},
  booktitle = {2024 IEEE Symposium on Security and Privacy (SP)},
  year      = {2024},
  pages     = {3840--3865},
  doi       = {10.1109/SP54263.2024.00255}
}

@inproceedings{osdi25picsou,
  author    = {Frank, Reginald and Murray, Micah and Tankuranand, Chawinphat and Yoo, Junseo and Xu, Ethan and Crooks, Natacha and Gupta, Suyash and Kapritsos, Manos},
  title     = {Picsou: Enabling Replicated State Machines to Communicate Efficiently},
  booktitle = {19th USENIX Symposium on Operating Systems Design and Implementation (OSDI 25)},
  year      = {2025},
  pages     = {39--56}
}

@inproceedings{raid24bridges,
  author    = {Zhang, Mengya and Zhang, Xiaokuan and Zhang, Yinqian and Lin, Zhiqiang},
  title     = {Security of Cross-chain Bridges: Attack Surfaces, Defenses, and Open Problems},
  booktitle = {The 27th International Symposium on Research in Attacks, Intrusions and Defenses (RAID '24)},
  year      = {2024},
  pages     = {298--316},
  doi       = {10.1145/3678890.3678894}
}


%% file: _bridges.bib
@misc{wormhole,
  title = {Wormhole},
  howpublished = {\url{https://wormhole.com/}},
}

@misc{ccip_v1,
  title = {{Chainlink CCIP V1}},
  howpublished = {\url{https://docs.chain.link/ccip/v1}},
}

@misc{ccip_v2,
  title = {{Chainlink CCIP V2}},
  howpublished = {\url{https://docs.chain.link/ccip/v2}},
}

@misc{axelar,
  title = {Axelar},
  howpublished = {\url{https://www.axelar.network/}},
}

@misc{axelarscan,
  title = {Axelarscan {GMP API}},
  howpublished = {\url{https://api.axelarscan.io/gmp/searchGMP}},
}

@misc{ccipexplorer,
  title = {{CCIP Explorer API v2}},
  howpublished = {\url{https://api.ccip.chain.link/v2/messages}},
}

@misc{layerzeroscan,
title = {{LayerZero Scan API}},
  howpublished = {\url{https://metadata.layerzero-api.com/v1/metadata}},
}

@misc{layerzero,
      title = {{LayerZero}},
  howpublished = {\url{https://layerzero.network/}},
}

@misc{IBC,
  title = {{Inter-Blockchain Communication protocol (IBC)}},
  howpublished = {\url{https://ibcprotocol.dev/}},
}

@inproceedings{xie2022zkbridge,
  title     = {{zkBridge}: Trustless Cross-Chain Bridges Made Practical},
  author    = {Xie, Tiancheng and Zhang, Jiaheng and Cheng, Zerui and
               Zhang, Fan and Zhang, Yupeng and Jia, Yongzheng and
               Boneh, Dan and Song, Dawn},
  booktitle = {Proceedings of the 2022 ACM SIGSAC Conference on Computer
               and Communications Security},
  pages     = {3003--3017},
  year      = {2022}
}

@inproceedings{zamyatin2019xclaim,
  title        = {{Xclaim}: Trustless, Interoperable, Cryptocurrency-Backed Assets},
  author       = {Zamyatin, Alexei and Harz, Dominik and Lind, Joshua and
                  Panayiotou, Panayiotis and Gervais, Arthur and
                  Knottenbelt, William},
  booktitle    = {2019 IEEE Symposium on Security and Privacy (SP)},
  pages        = {193--210},
  year         = {2019},
  organization = {IEEE}
}

@inproceedings{flyclient,
  author    = {B{\"u}nz, Benedikt and Kiffer, Lucianna and Luu, Loi and
               Zamani, Mahdi},
  title     = {{FlyClient}: Super-Light Clients for Cryptocurrencies},
  booktitle = {2020 IEEE Symposium on Security and Privacy (SP)},
  pages     = {928--946},
  year      = {2020},
  doi       = {10.1109/SP40000.2020.00049}
}

@misc{ccip-offramp-2,
  author       = {{Chainlink Labs}},
  title        = {{CCIP OffRamp 2.0.0}: Solidity Implementation},
  howpublished          = {\url{https://github.com/smartcontractkit/chainlink-ccip/blob/main/chains/evm/contracts/offRamp/OffRamp.sol}},
}

@misc{axelar-amplifier-gateway,
  author       = {{Axelar Network}},
  title        = {{Axelar BaseAmplifierGateway}: Solidity Implementation},
  howpublished          = {\url{https://github.com/axelarnetwork/axelar-gmp-sdk-solidity/blob/main/contracts/gateway/BaseAmplifierGateway.sol}},
}


%% file: _related_work.bib
@article{huang2025cross,
  title={Cross-consensus reliable broadcast and its applications},
  author={Huang, Yue and Wang, Xin and Zhang, Haibin and Duan, Sisi},
  journal={Cryptology ePrint Archive},
  year={2025}
}

@inproceedings{aksoy2019aegean,
  title={Aegean: replication beyond the client-server model},
  author={Aksoy, Remzi Can and Kapritsos, Manos},
  booktitle={Proceedings of the 27th ACM Symposium on Operating Systems Principles},
  pages={385--398},
  year={2019}
}

@inproceedings{zamani2018rapidchain,
  title={Rapidchain: Scaling blockchain via full sharding},
  author={Zamani, Mahdi and Movahedi, Mahnush and Raykova, Mariana},
  booktitle={Proceedings of the 2018 ACM SIGSAC conference on computer and communications security},
  pages={931--948},
  year={2018}
}

@inproceedings{amiri2021sharper,
  title={Sharper: Sharding permissioned blockchains over network clusters},
  author={Amiri, Mohammad Javad and Agrawal, Divyakant and El Abbadi, Amr},
  booktitle={Proceedings of the 2021 international conference on management of data},
  pages={76--88},
  year={2021}
}

@article{gupta2020resilientdb,
  title={Resilientdb: Global scale resilient blockchain fabric},
  author={Gupta, Suyash and Rahnama, Sajjad and Hellings, Jelle and Sadoghi, Mohammad},
  journal={arXiv preprint arXiv:2002.00160},
  year={2020}
}

@inproceedings{hellings2022fault,
  title={The fault-tolerant cluster-sending problem},
  author={Hellings, Jelle and Sadoghi, Mohammad},
  booktitle={International Symposium on Foundations of Information and Knowledge Systems},
  pages={168--186},
  year={2022},
  organization={Springer}
}

@inproceedings{zamyatin2021sok,
  title={Sok: Communication across distributed ledgers},
  author={Zamyatin, Alexei and Al-Bassam, Mustafa and Zindros, Dionysis and Kokoris-Kogias, Eleftherios and Moreno-Sanchez, Pedro and Kiayias, Aggelos and Knottenbelt, William J},
  booktitle={International Conference on Financial Cryptography and Data Security},
  pages={3--36},
  year={2021},
  organization={Springer}
}

@inproceedings{herlihy2018atomic,
  title={Atomic cross-chain swaps},
  author={Herlihy, Maurice},
  booktitle={Proceedings of the 2018 ACM symposium on principles of distributed computing},
  pages={245--254},
  year={2018}
}

@article{zakhary2019atomic,
  title={Atomic commitment across blockchains},
  author={Zakhary, Victor and Agrawal, Divyakant and Abbadi, Amr El},
  journal={arXiv preprint arXiv:1905.02847},
  year={2019}
}

@inproceedings{cai2024enabling,
  title={Enabling complete atomicity for cross-chain applications through layered state commitments},
  author={Cai, Yuandi and Cheng, Ru and Zhou, Yifan and Zhang, Shijie and Xiao, Jiang and Jin, Hai},
  booktitle={2024 43rd International Symposium on Reliable Distributed Systems (SRDS)},
  pages={248--259},
  year={2024},
  organization={IEEE}
}

@article{cheng2026furion,
  title={Furion: Efficient and Atomic Cross-Blockchain Transactions Through Multi-Future Exploration},
  author={Cheng, Ru and Zhou, Yifan and Xiao, Jiang and Zhang, Shijie and Dong, Haoyu and Jin, Hai and Li, Bo},
  journal={IEEE Transactions on Knowledge and Data Engineering},
  year={2026},
  publisher={IEEE}
}

@inproceedings{lv2026mvcx,
  title={{MVCX}: An Efficient Multi-Version-Based Concurrency Control Scheme for Cross-Chain Smart Contract Transactions},
  author={Lv, Zhipeng and Liu, Xiulong and Ma, Liyuan and Xu, Hao and Li, Keqiu},
  booktitle={IEEE INFOCOM 2026-IEEE Conference on Computer Communications},
  pages={1--10},
  year={2026},
  organization={IEEE}
}
